\documentclass[10pt,authoryear]{article}

\usepackage[utf8]{inputenc}
\usepackage[T1]{fontenc}
\usepackage{amsmath,amssymb,amsfonts}
\usepackage{cases}
\usepackage{bm}
\usepackage{graphicx}
\usepackage{xcolor}
\usepackage{hyperref}
\usepackage[margin=1in]{geometry}
\usepackage{setspace}
\usepackage[title]{appendix}
\DeclareMathOperator\extr{extr}
\DeclareMathOperator{\tr}{tr}
\DeclareMathOperator{\sinc}{sinc}
\DeclareMathOperator{\Jinc}{jinc}
\newcommand{\lr}[1]{\left(#1\right)}
\newcommand{\slr}[1]{\left[#1\right]}
\newcommand{\glr}[1]{\left\{#1\right\}}
\newcommand{\expect}{\mathbb E_{\boldsymbol{\eta}} }
\newcommand{\avg}[1]{\langle #1 \rangle}
\newcommand{\pder}[2][]{\ensuremath{\frac{\partial#1}{\partial#2}}} 
\newcommand{\der}[2][]{\ensuremath{\frac{d#1}{d#2}}} 
\newcommand{\bb}[1]{\boldsymbol{#1}}
\newcommand{\norm}[1]{\left\lVert#1\right\rVert}
\definecolor{darkblue}{rgb}{0.0, 0.0, 0.55}

\newcommand{\ie}{\emph{i.e.}, }
\newcommand{\eg}{\emph{e.g.}, }

\usepackage[backend=biber,style=numeric, sorting=none]{biblatex}
\title{Hebbian Field Networks: a Theoretical Framework for Geometric Attractors}
\author{Martino S. Centonze\footnote{Theoretical Division, Los Alamos National Laboratory}}
\date{}

\begin{document}
\maketitle

\begin{abstract}
Continuous Attractor Neural Networks (CANNs) are a class of Recurrent Neural Networks whose synaptic couplings are local in the tuning manifold $\mathcal M$. These models are particularly effective in reproducing the functioning of specific biological cognitive tasks, such as spatial orientation and spatial navigation, which are operated by place and grid cells. However, analytic control is usually available only for specific kernel choices.
We show that the Battaglia-Treves (BT) neural network, one of the most celebrated models of place cells, in which couplings are dot products between vector embeddings of the tuning manifold, admits a second functional representation: the same couplings can be written as inner products between receptive fields in the Hilbert space $L^2(\mathcal M)$. Promoting this representation to a framework, which we call Hebbian Field Network (HFN), yields couplings that are positive semi-definite by construction. The BT model is recovered as the finite-rank case whose spectrum is concentrated on the first Fourier mode. For Boolean neurons with global inhibition and an extensive number of stored charts, we derive the Replica Symmetric quenched free energy, which depends on the kernel only through its spectrum. As a new, compactly supported example, we study indicator-function receptive fields, which give a triangular kernel with $\text{sinc}^2/\text{jinc}^2$ spectrum on the one- and two-dimensional flat torus. We solve the self-consistency equations, obtain the Retrieval, Spin-Glass and Paramagnetic phases, show how the critical load and the bump size depend on the receptive-field width and the global inhibition, and compare the theory with Monte Carlo simulations and finite-size scaling.
\end{abstract}

\section{Introduction}
Many biological neuronal circuits observed in living organisms, responsible for basic cognitive tasks such as space orientation and space navigation, are characterized by the emergence of striking regularities of their neuronal activity. 
Neuronal trajectories, in fact, have been observed to dynamically generate a low-dimensional Neural Manifold, which is responsible for the encoding of the relevant information related to the given cognitive task of interest.
For example, the activity of place cells, which have been discovered in the hippocampal CA1/CA3 regions of rodents \cite{o1971hippocampus,moser2008place}, encodes the position of the animal in the environment, while the population activity of grid cells within a single module has been shown to reside on a two-dimensional toroidal manifold \cite{gardner2022toroidal}. The activity of E-PG neurons, discovered in the ellipsoid body of fruit flies \cite{seelig2015neural, kim2017ring, turner2017angular}, form a remarkably annular manifold that encodes the angle that describes the planar orientation of the animal during its motion. In addition, the discovery of grid cells in the Medial Entorhinal Cortex (MEC) of mammals \cite{hafting2005microstructure}, with their firing activity forming remarkable hexagonal grid patterns, has led to the question of how these geometrical regularities can emerge from a set of interacting neurons and which models capture such behaviors \cite{chung2021neural, langdon2023unifying}. Interestingly, these spatial regularities often share fundamental features with patterns found in other neural systems, such as the orientation columns of the visual cortex \cite{hubel1962receptive,ben1995theory}.\\
Many models of artificial neural networks have been proposed over the years \cite{tsodyks1995associative,zhang1996representation,samsonovich1997path,battaglia1998attractor,compte2000synaptic,fuhs2006spin,rolls2006entorhinal,couey2013recurrent} that try to replicate the functioning of such systems, where it is evident that geometry plays a key role. The general consensus is that the physical arrangement of neurons in the neuronal circuit and their synaptic connections shape the neuronal dynamics and are the ultimate factors responsible for the emergence of such regular patterns. However, how such neuronal synapses are able to reflect these geometries is still an open question. In order to provide a simple example of how geometric interactions can shape the Neural Manifold, let us consider the simplest, yet most insightful case of the E-PG neurons, a remarkable case in which the topographic arrangement of neurons and their associated neural manifold coincide. These neurons are topographically arranged on an annular shape $\mathcal S_1$ in the ellipsoid body; they fire in local bumps of activity, often called coherent states in order to underline their coherent spatial phase. The geometric center of such bumps is a direct representation of the angular orientation of the animal in planar space, as it has been shown that these bumps move on the annular manifold coherently with the animal's motion in space.\\
In other, possibly more complex neuronal circuits, however, such one-to-one correspondence between topographical arrangement of neurons and the geometric properties underlying the cognitive task is less evident or simply not present. 
One example of this is given by place and grid cells, which have been found in the hippocampal cortex (CA1/CA3 regions) and in the medial entorhinal cortex (MEC) of mammals, which are responsible for space-localization and space-navigation. In particular, place cells produce coherent states on a two-dimensional manifold representing the position of the animal in space, while grid cells produce remarkably regular, bi-dimensional, hexagonal patterns which are believed to constitute the spatial coordinate system of mammals. In both cases, however, the topographic disposition of neurons and the geometric properties of such neuronal patterns do not coincide, and the activity of such neurons looks disordered at the topographic level, \cite{muller1987spatial,redish2001independence,gu2018map}. This form of geometric abstraction has been observed not only in spatial navigation but also in the representation of non-spatial variables within the hippocampus and prefrontal cortex \cite{bernardi2020geometry}, leading to the idea of a universal underlying mechanism for encoding the information that generates the Neural Manifold.\\
Typically, neurons that are "close" in the tuning manifold are strongly correlated, while neurons that are "far" in the tuning manifold are uncorrelated or anti-correlated, depending on the particular assumption of the model. 
Several models have been proposed to replicate such geometric property with artificial neural networks (ANN). All these models are characterized by a map between the tuning space, hereafter denoted by the couple $(\mathcal M,\mathbf g)$ constituted by the $D-$dimensional manifold $\mathcal M$ and the metric tensor $\mathbf g$ that allows us to compute distances, and the synaptic matrix given by a kernel function. The kernel is realized as a function of the \emph{position} of couples of neurons in the tuning manifold that produces a non-linear output \cite{amari1977dynamics,wu2016continuous,burak2009accurate}. This has direct consequences over the dynamics of the Recurrent Neural Networks (RNN) that fall within this class of models. 
As a comparison, consider the Hopfield model \cite{hopfield1982neural}, where the tuning manifold is a high-dimensional set of discrete patterns, which leads to a dynamics that is characterized, at low temperatures, by the presence of localized discrete attractors separated by high energy walls, \cite{AGS}. In Continuous Attractor Neural Networks (CANN) \cite{amari1977dynamics,wu2016continuous} instead, the tuning space is a smooth topological manifold: for smooth kernels, the local isometry that connects it to the synaptic matrix ensures that the energy function is characterized by correspondingly smooth continuous attractors, where the neural activity can slide without energy cost along the intrinsic coordinates of the tuning space.\\
The paper is organized as follows. In Sec. \ref{sec:conditions} we discuss which synaptic kernels are natural for a CANN with Hebbian couplings on a Riemannian manifold, and show how locality, positive semi-definiteness and Hebbian plasticity single out, to leading order, the cosine kernel through a local isometry between the tuning manifold and the embedding space. In Secs. \ref{sec:BT} and \ref{sec:HFN} we show that the Battaglia-Treves (BT) model, which realizes this construction, admits a second, functional representation in terms of receptive fields in $L^2(\mathcal M)$, and we promote it to a framework: the Hebbian Field Network (HFN). BT is the finite-rank member of this class, and we introduce a new, compactly supported example based on indicator-function receptive fields. In Sec. \ref{sec:HFNeq} we derive, for Boolean neurons with global inhibition, the Replica Symmetric (RS) expression of the quenched free energy, which depends on the kernel only through its spectrum on homogeneous manifolds, and we solve the saddle point equations to obtain the phase diagrams on the one- and two-dimensional flat torus, and we verify our results with Monte Carlo simulations, showing that they are consistent with the theoretical predictions.

\section{The dynamics of Continuous Attractor Neural Networks and the characterization of Hebbian Field Networks}\label{sec:first}
Continuous Attractor Neural Networks (CANNs) are recurrent neural networks that feature local neuronal interactions on a given metric space $(\mathcal M,\mathbf g)$, the tuning space. We assume that such interactions --described by the synaptic matrix $\mathbf J$-- involve pairs of neurons that reside at different positions on the tuning manifold, specified by the intrinsic coordinates $\mathbf x,\mathbf x' \in \mathcal M$, such that the synaptic matrix is evaluated at these coordinates: $\mathbf J=J(\mathbf x,\mathbf x')$.
In their continuous formulation, the dynamics of the CANN is described by the neural field equation, \ie the Langevin dynamics that describes the time-evolution of the \emph{pre-synaptic potential} field $u(\mathbf x)$ in terms of the \emph{post-synaptic potential} field\footnote{Notice that, in a realistic model of biological neurons, the pre- and post-synaptic potentials are, respectively, the input current received by the given neuron and its response in terms of its firing rate, \ie the short-time average of the spikes it emits.} $s(\mathbf x')$ at any given coordinates $\mathbf x,\mathbf x' \in \mathcal M$, \ie
\begin{subequations}
\begin{align}\label{eq:continuousdyn}
    &\tau \pder[u(\mathbf x,t)]{t} = -u(\mathbf x,t) + \int_{\mathcal M} d\rho(\mathbf x')\ J(\mathbf x,\mathbf x') s(\mathbf x',t) + I(\mathbf x,t) +\epsilon(t),\\
    &s(\mathbf x',t) = \phi(\gamma u(\mathbf x',t))\label{eq:pre-post},\\
    &\avg{\epsilon(t)\epsilon(t')}=2\tau\beta^{-1}\delta(t-t'),\label{eq:noisecorr}
\end{align}
\end{subequations}
where 
\begin{align}\label{eq:pdf}
d\rho(\mathbf x')=\frac{\sqrt{|\mathbf g|}}{V} d^D \mathbf x',
\end{align}
is the covariant measure --per unit volume $V=\text{Vol}(\mathcal M)$-- associated with the metric space $(\mathcal M,\mathbf g)$, with $|\mathbf g|=\det \mathbf g$ being the determinant of the metric tensor, $I(\mathbf x,t)$ is the input external current, \eqref{eq:pre-post} is the input-output relation of neurons expressed by a monotonically increasing real function $\phi$ with gain $\gamma >0$, 
\eqref{eq:noisecorr} is the standard synaptic white noise of \emph{temperature}\footnote{Here we borrow the standard language and notation of Statistical Physics, where, in natural units, the temperature is defined as the inverse of the thermal noise $\beta$.} $T=\beta^{-1}$ and
$\tau$ is the characteristic timescale of the dynamics.\\
In the discrete formulation, one has to sample neurons' coordinates on the manifold $\mathcal M$ with a given underlying distribution, which is generally the result of a learning process; its derivation does not, however, constitute the topic of this work. In order to preserve the compatibility with the continuous case, we assume that the probability density function from which neurons' coordinates are sampled is given by
\eqref{eq:pdf}.\footnote{Notice that it has the correct normalization, since by definition $\int_{\mathcal M} \sqrt{|\mathbf g|} d^D \mathbf x'=V$.}
The discrete neural field equation is:
\begin{align}
    &\tau \pder[u_i(t)]{t} = -u_i(t) +\frac{1}{N}\sum_{j=1}^N\ J_{ij} s_j(t) + I_i(t)+\epsilon(t),\label{eq:discretedyn}
\end{align}
where we have formally replaced $u(\mathbf x,t) \to u_i(t), s(\mathbf x,t) \to s_i(t), J(\mathbf x,\mathbf x') \to J_{ij}$ and $\int_{\mathcal M} d\rho \to \frac{1}{N}\sum_{j=1}^N$.\\
For symmetric interactions $J_{ij}=J_{ji}$, the dynamics is purely deterministic in the zero temperature limit $T\to0$. It is then a standard result to show that the system admits a Lyapunov function, that (in the absence of input currents $I_i=0$) reads
\begin{align}\label{eq:Lyap}
    \mathcal H=-\frac{1}{2N}\sum_{i,j=1}^N J_{ij} \ s_i s_j + c(\boldsymbol s) ,
\end{align}
where $c(\boldsymbol s)=\sum_{i=1}^N \int^{s_i} ds_i'\ \phi^{-1}(s_i')$ is a term arising from the input-output relation provided by eq. \eqref{eq:pre-post}. 
The Lyapunov function \eqref{eq:Lyap} is a decreasing function of time $t$ over the trajectories of the dynamics, that is:
\begin{align}
    \der[\mathcal H]{t} = - \tau \sum_i \phi'(\gamma u_i(t)) \lr{\der[u_i(t)]{t}}^2 \leq 0,
\end{align}
because $\phi$ is an increasing function of its argument (such that $\phi'(\gamma u_i)>0$). We can  therefore identify the equilibrium states of the dynamical system \eqref{eq:discretedyn} with the \emph{global} minima of \eqref{eq:Lyap}, and eventually set a small but finite temperature $T=\beta^{-1}$ to search for these global minima with a MCMC algorithm. For a given finite value of the synaptic noise $\beta<\infty$, in fact, the dynamics of the network is not deterministic. It can be studied by introducing the likelihood at time $t$, $p_t(\boldsymbol s| \boldsymbol J)$, that --thanks to Detailed Balance granted by the symmetry of $\mathbf J$, see \cite{coolen2005theory}--  converges for $t\to \infty$ to the Boltzmann-Gibbs measure:
\begin{align}\label{eq:likelihood}
    \lim_{t \to \infty}p_t(\boldsymbol s| \boldsymbol J) = p_{\infty}(\boldsymbol s | \boldsymbol J)=Z^{-1}(\boldsymbol J) \ e^{-\beta \mathcal{H}(\boldsymbol  s| \boldsymbol J)}, 
\end{align}
where $Z(\boldsymbol J)$ is the {\em partition function}:
\begin{align}
    Z(\boldsymbol J)=\tr_{\boldsymbol s}e^{-\beta \mathcal H(\boldsymbol  s| \boldsymbol J)}.
\end{align}

\subsection{Geometric principles for Hebbian CANN kernels}\label{sec:conditions}
In this section we ask which synaptic kernels are natural for a CANN with Hebbian couplings on a Riemannian tuning manifold $(\mathcal M, \textbf g)$, and we show how three principles (locality, positive semi-definiteness and Hebbian plasticity) single out, to leading order, the cosine kernel. We also show how such principles result in a local isometry between the tuning manifold and the embedding space where the feature vectors live, a property of the kernels so obtained. In Sec. \ref{sec:HFN} we will see which of these features can be relaxed, and what is gained by doing so.

\paragraph{Locality.} 
Locality requires the synaptic matrix to be a function of the geodesic distance $d_g(\mathbf x_i,\mathbf x_j)$ between the tuning coordinates of the neurons,
\begin{equation}\label{eq:localK}
    J(\mathbf x_i,\mathbf x_j)=K(d_g(\mathbf x_i,\mathbf x_j))
\end{equation}
and not on their absolute positions, \cite{amari1977dynamics}. 
This definition of the synaptic matrix is central to the neural basis of cognitive maps \cite{mcnaughton2006path}. However, taken globally, this requirement is problematic. It is in contrast with the sparse and local connectivity of biological circuits, and for exponential kernels such as the Gaussian, a global function of the geodesic distance fails to be positive semi-definite on non-Euclidean manifolds \cite{feragen2015geodesic}. We therefore impose \eqref{eq:localK} only at small distances, \ie only when $d_g(\mathbf x_i,\mathbf x_j)$ is small enough compared to the intrinsic local curvature of $\mathcal M$, allowing us to approximate the local kernel $K$ with a biologically plausible form derived by the Hebbian principle.

\paragraph{Positive semi-definiteness (PSD).} PSD requires that the synaptic matrix $J_{ij}$ is chosen such that $\mathbf J\succeq0$, \ie $\sum_{i,j} c_i c_j \ J_{ij}\geq 0$ for every real coefficient $c_i,c_j \in \mathbb R$.\\
We stress that PSD is not a condition for the energy to be bounded below: with $\mathcal H$ in the form of \eqref{eq:Lyap}, boundedness is ensured by the non-linearity $c(s)$, which for Boolean or otherwise compact neuronal states is automatic, while for unbounded units requires a bound on the gain. 
What PSD guarantees is that $J$ is a Gram matrix. This makes the Hebbian representation below possible, and it allows a duality with real Gaussian hidden units and makes the Gaussian integrals of the replica calculation well defined.
\begin{figure}
\vspace{-18mm}
    \centering
    \includegraphics[width=0.5\linewidth]{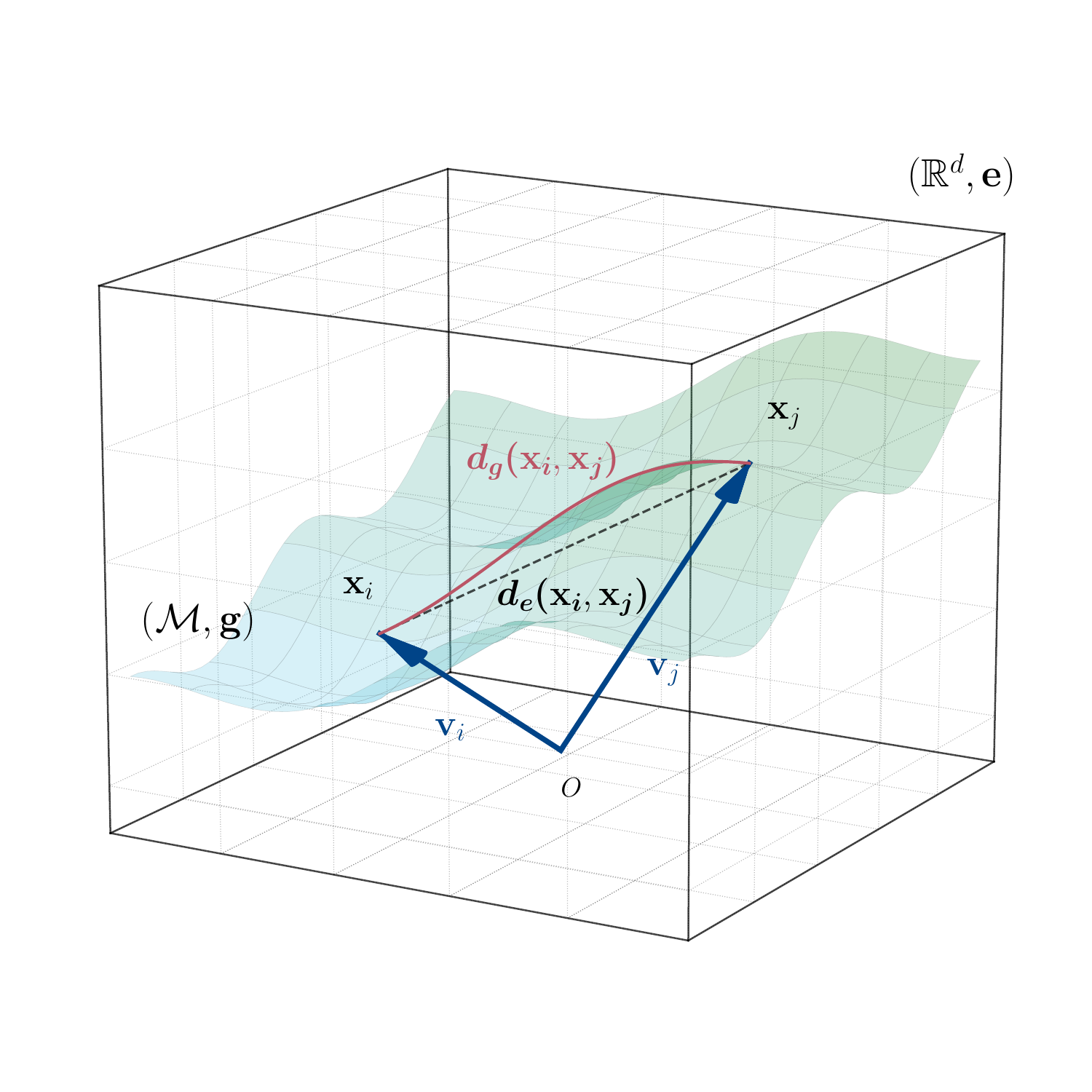}
    \raisebox{8mm}{\includegraphics[width=0.35\linewidth]{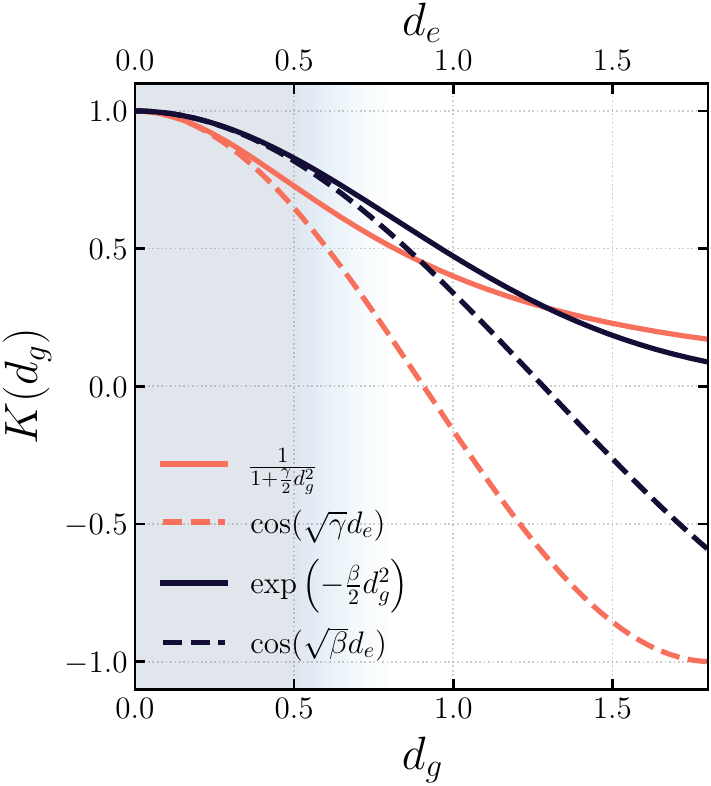}}
    \vspace{-10mm}
    \caption{\emph{Left:} embedding of a Riemannian manifold $(\mathcal{M}, \mathbf{g})$ into the ambient Euclidean space $(\mathbb{R}^d, \mathbf{e})$, highlighting the discrepancy between the intrinsic geodesic distance $d_g(\mathbf{x}_i, \mathbf{x}_j)$ and the chordal Euclidean distance $d_e(\mathbf{x}_i, \mathbf{x}_j)=\lvert\lvert \mathbf{v}_i - \mathbf{v}_j \rvert\rvert$. 
    \emph{Right:} the second-order Taylor matching between intrinsic geometries and ambient representations for a Gaussian kernel ($\exp(-\frac{\beta}{2} d_g^2)$ with $\beta = 1.5$, dark blue solid line) and a Cauchy kernel ($(1 + \frac{\gamma}{2} d_g^2)^{-1}$ with $\gamma = 3.0$, orange solid line) and the respective cosine approximations $\cos(\sqrt{\beta}\ d_e)$ and $\cos(\sqrt{\gamma}\ d_e)$. 
    As the geodesic distance increases beyond the local isometry threshold the curves naturally diverge due to higher-order geometric terms of order $\mathcal O(d_g^4)$.}
    \label{fig:placeholder}
\end{figure}
\paragraph{Hebbian plasticity and embedding.} 
Any smooth manifold can be isometrically embedded in some larger $\mathbb R^d$ space, with $d > \text{dim}(\mathcal M)$ (Nash \cite{nash1956isometric}). We only assume that a map $v : \mathcal M \to \mathbb R^d$ exists, without requiring it to be globally isometric. 
This allows us to introduce a vector representation of the neuronal coordinates $\mathbf x_i,\mathbf x_j$, given by the $d-$dimensional vectors $\mathbf v_i, \mathbf v_j \in \mathbb R^d$, generating a vector space equipped with the standard scalar product, $(\mathbb R^d, \cdot)$. This space is equipped with the Euclidean distance $d_e=\lvert\lvert \mathbf v_i - \mathbf v_j \rvert\rvert$, \ie the Euclidean norm.
Following the principle that "neurons that fire together, wire together" \cite{hebb1949organization}, we write the synaptic matrix as the dot-product of the neural representations \cite{hopfield1982neural}:
\begin{align}\label{eq:hebb}
    J(\mathbf x_i, \mathbf x_j)= \mathbf v(\mathbf x_i) \cdot \mathbf v(\mathbf x_j).
\end{align}
By Moore-Aronszajn \cite{aronszajn1950theory}, every PSD kernel admits some representation of this form, so \eqref{eq:hebb} is a sufficient and biologically natural way to ensure PSD, not a necessary one. For \eqref{eq:hebb} the Euclidean distance in the ambient space is related to the dot product by $d_e^2=\lvert\lvert \mathbf v_i - \mathbf v_j \rvert\rvert^2 = \lvert\lvert \mathbf v_i\rvert\rvert^2 + \lvert\lvert \mathbf v_j \rvert\rvert^2 - 2 \ \mathbf v_i \cdot \mathbf v_j$.

\paragraph{Local isometry.}
The two definitions we gave for the synaptic matrix $J_{ij}$, eqs. \eqref{eq:localK}, \eqref{eq:hebb}, represent two independent characterizations for the same object, and for a generic curved manifold they are not compatible globally (Fig. \ref{fig:placeholder} - \emph{left}). They can however be reconciled to leading order, since a smooth manifold is locally approximated by its tangent plane. Normalizing $K(0) = 1$ and $\lvert\lvert \mathbf v\rvert\rvert=1$, we require
\begin{equation}\label{eq:geom_constraint}
    K(d_g(\mathbf{x}_i, \mathbf{x}_j)) = \mathbf v(\mathbf x_i) \cdot \mathbf v(\mathbf x_j)=1-\frac{1}{2} \ d^2_e(\mathbf v_i,\mathbf v_j), \quad d_e,d_g \ll 1,
\end{equation}
We expand the left-hand side to second order in $d_g$, which leads to:
\begin{subequations}
\begin{align}\label{eq:liso}
&d_e^2 =-K''(0)\ d_g^2 + \mathcal O(d_g^4),\\ 
\label{eq:kernelsisometry}
&K'(0)=0, \quad K''(0)<0,
\end{align}    
\end{subequations}
where $K'(d_g),K''(d_g)$ are the first and second derivatives of the kernel as a function of the geodesic distance $d_g$, evaluated at $d_g=0$. 
Conditions \eqref{eq:kernelsisometry} are therefore what is needed for the ambient and intrinsic distances to be proportional at leading order, so that the embedding is locally isometric up to the scale factor $-K''(0)$. Any smooth kernel satisfying \eqref{eq:kernelsisometry} is locally approximated by $\cos(\sqrt{-K''(0)}\ d_g)$, which is the kernel generated by the dot product on the right-hand side of \eqref{eq:hebb}. Fig. \ref{fig:placeholder} (\emph{right}) shows this for the Gaussian and Cauchy kernels: the approximation holds for small $d_g$, and the curves separate at order $\mathcal O(d_g^4)$, such that the isometry is local at second order but not global.
\begin{figure}
    \centering
    \includegraphics[width=0.49\linewidth]{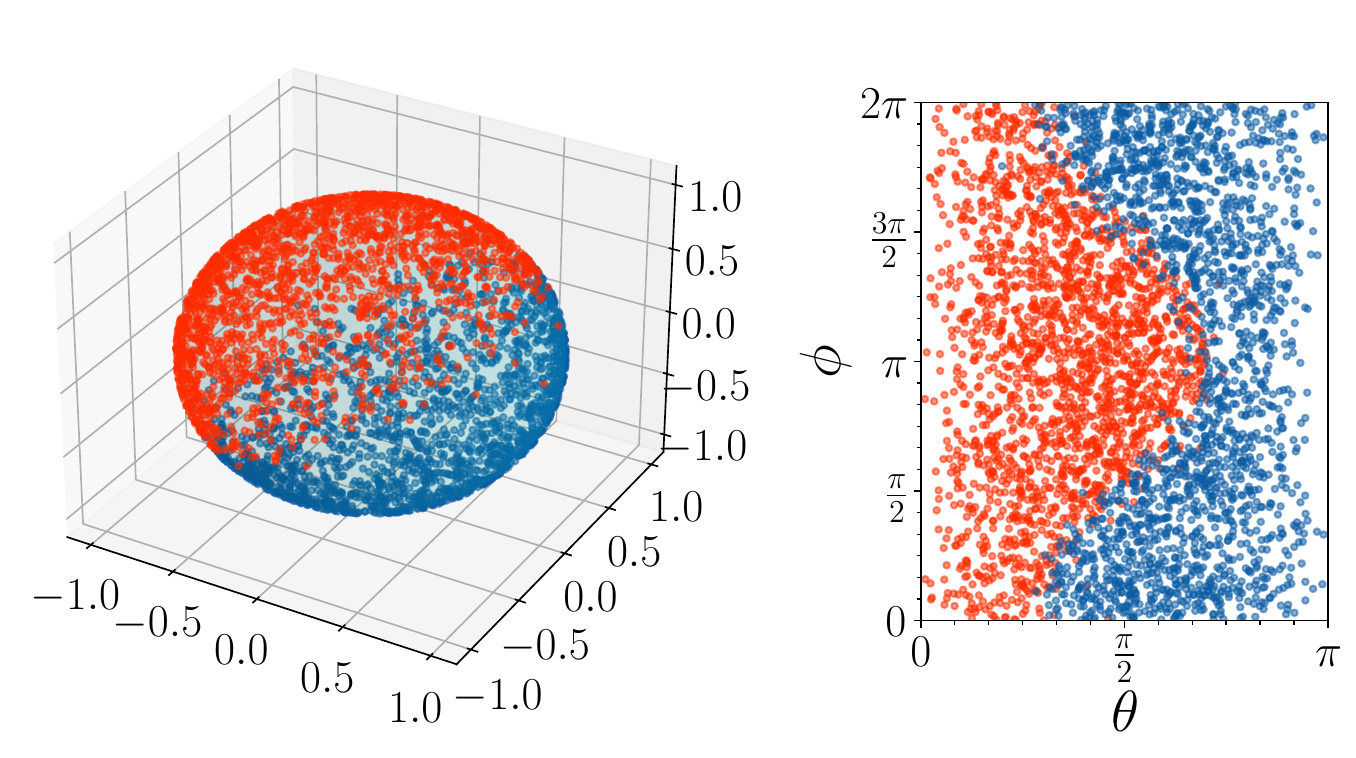}
    \includegraphics[width=0.49\linewidth]{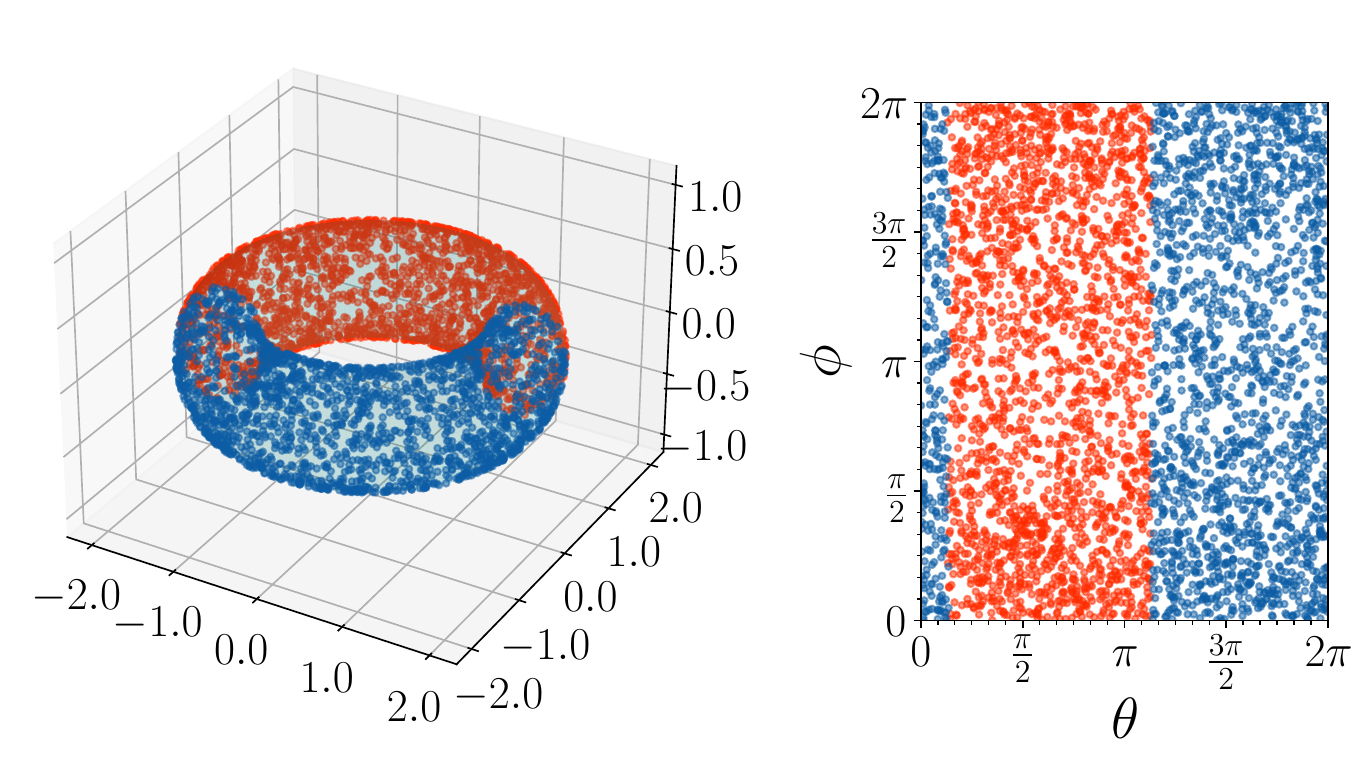}
    \caption{Coherent bumps of neuronal activity are obtained by simulating the BT model with MCMC dynamics on the sphere (first and second plot from the \emph{left}) and the torus (last two plots on the \emph{right}), showing active neurons (in red) and inactive neurons (in blue). The simulations have been conducted on the BT model at zero inhibition with $N=4000$ neurons, $P=4$ maps at low temperature (neural noise of $\beta=10^3$) by letting the model thermalize in $N_{steps}=1000$ steps. The \emph{second} and \emph{fourth} plots (from the \emph{left}) show the neuronal activity in the plane of intrinsic coordinates $(\theta,\phi)$ on the sphere and the torus respectively. }
    \label{fig:BT}
\end{figure}
In local coordinates, the embedding $v = f(x)$ satisfies the isometric-embedding condition
\begin{align}\label{eq:isomapping}
	\sum_{\alpha, \beta=1}^d \delta_{\alpha \beta} \pder[f^\alpha]{x^a} \pder[f^\beta]{x^b} = -K''(0)\ g_{ab}.
\end{align}
which fixes the scale factor through the kernel itself. A solution of \eqref{eq:isomapping} always exists for $d$ large enough (Nash \cite{nash1956isometric}), and for manifolds with a known embedding (the circle, the sphere, the torus) it is available in closed form, with $\mathbf v$ given by the embedding map itself. 

\subsection{The Battaglia-Treves model and its two representations}\label{sec:BT}
\paragraph{Vector representation.} 
The Battaglia and Treves (BT) model of place cells realizes the construction of Sec. \ref{sec:conditions}: for explicitly embedded manifolds or hypersurfaces, such as the circle, the sphere or the torus, the mapping $f$ defining the extrinsic coordinates is known a priori, so that eq. \eqref{eq:isomapping} is solved by construction and the neuronal representation is given, in components, by the map itself:
\begin{equation}\label{eq:BT-mapping}
    \mathbf v=v^\alpha=f^\alpha(\mathbf x), \quad \alpha=1,\dots,d.
\end{equation}
On the circle $S^1$ one has $\mathbf v = (\cos \theta, \sin \theta) \in \mathbb R^2$, hence $K = \cos$, $K''(0)= -1$, $\mathbf g=\mathbf \delta$: eq. \eqref{eq:isomapping} holds with equality and the map is an isometry of the curve with respect to arc length.\\
The kernel associated with this construction can be computed via the scalar product in $\mathbb R^d$ following eq. \eqref{eq:hebb}.
This model was first proposed by Battaglia and Treves (BT) \cite{battaglia1998attractor}, as a model of place cells: it is able to account for a remarkable property of place cells, remapping: as the animal navigates through different environments, place cells recombine their \emph{place fields} accordingly (that is, their coordinates in the manifold associated with their vectorial representation in eq. \eqref{eq:BT-mapping}), showing how a single neuronal circuit is able to account for multiple environments. 
Therefore, the synaptic matrix has to account for a given number $P>1$ of statistically independent samplings of the coordinates of the neurons in the manifold $\mathcal M$: $\{\mathbf x_i^\mu\}_{i=1,\dots,N}^{\mu=1,\dots,P}$; the image of these coordinates is provided by some map $f$ and produces, for each sample in $\mathcal M$, the vectors $\{\mathbf v_i^\mu\}^{\mu=1,\dots,P}_{i=1,\dots,N}$. The implementation of remapping in the Hebbian kernel is simple: it is a linear superposition over the multi-chart index $\mu=1,\dots,P$, that reads
\begin{equation}\label{eq:BT}
    J_{ij}=\sum_{\mu=1}^P \mathbf v^\mu_i \cdot \mathbf v^\mu_j .
\end{equation}
The definition in eq. \eqref{eq:BT} resembles the synaptic matrix of the Hopfield model, with the key distinction that in the BT model there are no explicit stored memories in the form of patterns but, rather, multiple independent charts (that is, the vector coordinates associated with each ambient space); in this context, memories form spontaneously as a result of local interactions in a given chart rather than being explicitly recalled in the form of fixed, memorized patterns. The explicit geometrical shape of such memories resembles the `bumps' of neuronal activity observed in biological circuits, such as E-PG neurons in fruit flies. Their shape is shown in Fig.~\ref{fig:BT}, for the case of the two-dimensional torus and the sphere.
Notice that, since the samples of coordinates are statistically independent, the kernel \eqref{eq:BT} is able to produce neuronal states that are coherent in one chart (\ie any specific realization of coordinates $\nu$) while remaining disordered in the others $\mu\neq \nu$, \ie below the critical load of the model $\alpha_c(\beta)$, which will be defined in the following.\\
It is possible to study the equilibrium properties of the BT model with tools inherited from Statistical Mechanics and spin glasses, such as the Replica Trick \cite{coolen2005theory} and the Guerra interpolation technique \cite{barra2010replica}, which, in the case of the BT model, have been applied to the case of the torus \cite{battaglia1998attractor} and the sphere \cite{Centonze2025Analytical} in $D-$dimensions. The analyses show that the retrieval capacity of the BT model decreases with the dimension $D$. This implies that, in order to scale up the dimension of the manifold by keeping the linear density of neurons constant, one has to go to higher interaction orders. 
Therefore, dense extensions of the BT model have been proposed \cite{barra2026supralinear} in order to account for the encoding of dense high-dimensional manifolds while keeping the number of neurons reasonable enough. In the remainder of this work we stick to pairwise interactions for simplicity, as both pairwise and dense models produce the same phenomenology of coherent states.\\
\paragraph{Functional representation.} 
The dot product in \eqref{eq:hebb} has a functional counterpart. Let $\bb \eta_i \in L^2(\mathcal M)$ be a function on the manifold associated with neuron $i$. Let us define the functional scalar product
\begin{equation}\label{eq:Hilbert-scalarprod}
    \bb \eta_i \cdot \bb \eta_j =  \int_{\mathcal{M}} d\mu(\mathbf z) \ \eta_i(\mathbf z) \eta_j(\mathbf z),
\end{equation}
where $d\mu(\mathbf z)=\sqrt{|\mathbf g|} \ d^D z$ is the invariant volume measure of the manifold $\mathcal{M}$.\footnote{Notice the difference between $d\mu$ and $d\rho$ is just a global volume factor: $d\rho=d\mu/V$.}
Replacing the vectors $\mathbf v_i$ by the fields $\bb \eta_i$ in \eqref{eq:hebb} we obtain the Hebbian kernel
\begin{equation}\label{eq:HK}
    K(\mathbf x_i,\mathbf x_j)=\frac{ \bb \eta_i \cdot \bb \eta_j }{V}=\int_{\mathcal{M}} d\rho(\mathbf z) \ \eta(\mathbf z,\mathbf x_i) \eta(\mathbf z, \mathbf x_j),
\end{equation}
where $\eta(\mathbf z,\mathbf x_i)\equiv  \eta_i(\mathbf z)$ denotes the field associated with a neuron anchored at $\mathbf x_i \in \mathcal M$ and we have normalized the dot product to the volume $V$. Like \eqref{eq:hebb}, this is a Gram matrix, hence positive semi-definite, with the dot product replaced by the $L^2$ scalar product.\\ \\
The two representations are related as follows. The BT model is recovered on $S^1$ by $\eta(z,x)= \sqrt 2 \cos(x- z)$: then $\int d\mu(z) \eta(x,z) \eta(x',z)=2\pi \cos(x-x')$, so that $K =\cos$ and $V=2\pi$. This field has finite rank, since it lives in the two-dimensional space spanned by $\cos z$ and $\sin z$, and the kernel has only two non-zero eigenvalues, $\kappa_1 = \kappa_{-1} = 1/2$. A generic choice of $\eta$ lives instead in an infinite-dimensional subspace, with no reason for the spectrum to be concentrated on the first Fourier mode.\\
By the Moore-Aronszajn theorem \cite{aronszajn1950theory} every PSD kernel admits a decomposition of this type, so the existence of a functional representation is not in itself the point. What it provides is a way of constructing kernels by choosing the fields $\eta$ directly, in particular localized fields, and of reading the spectrum of $K$ off the Fourier transform of $\eta$. The BT model is then the finite-rank member of a larger class, and the next section studies what changes when $\eta$ is localized and the rank is infinite.

\subsection{Hebbian Field Networks}\label{sec:HFN}
In this section we exploit the functional representation \eqref{eq:Hilbert-scalarprod}–\eqref{eq:HK} to build kernels directly from the fields $\eta$. We call the resulting class of models Hebbian Field Networks (HFNs). Unlike the cosine fields of the BT model, which is the finite-rank member of this class, we choose fields that decay with distance. Local kernels that decay with distance are naturally generated, according to \eqref{eq:HK}, by fields that also decay with distance.
This condition is naturally satisfied by well-localized fields: the fields $\bb \eta$ can be seen as indicators of the characteristic regions within which a given neuron is excited by the presence of other neighboring units. From a geometric point of view, this description is compatible with a topological characterization of synaptic interactions, while, from a neurophysiological perspective, such description characterizes such fields as \emph{receptive fields} of neurons.
Notice that receptive fields are completely agnostic about the curvature of the tuning manifold, which is entirely captured by the Jacobian factor in the integral. The Jacobian factor, normalized by the total volume $V$ of the compact manifold, plays the role of a prior distribution $\rho$ (as defined in eq. \eqref{eq:pdf}) for the centers of such fields, also called \emph{anchor points}.\\This perspective opens an intriguing venue for the learning problem within the HFN framework: from an information-geometric perspective, training such a network on empirical neural data implies finding a mapping that associates the minimal statistics of one- and two-point correlation functions to the intrinsic geometry of $\mathcal{M}$ that, according to the dynamical rule \eqref{eq:discretedyn}, reproduces the observed activity.
In this regard, the local metric distortion $\sqrt{|\mathbf{g}(\mathbf{z})|}$ acts as an effective spatial density potential for the anchor points in the learning phase: regions characterized by highly correlated neural activity and dense population firing will geometrically map onto patches of the manifold with an expanded local volume measure, while weakly correlated neurons will be mapped at distances greater than a characteristic linear scale $\delta \sim V^{1/D}$.
\begin{figure}
 \centering
    \includegraphics[width=.9\linewidth]{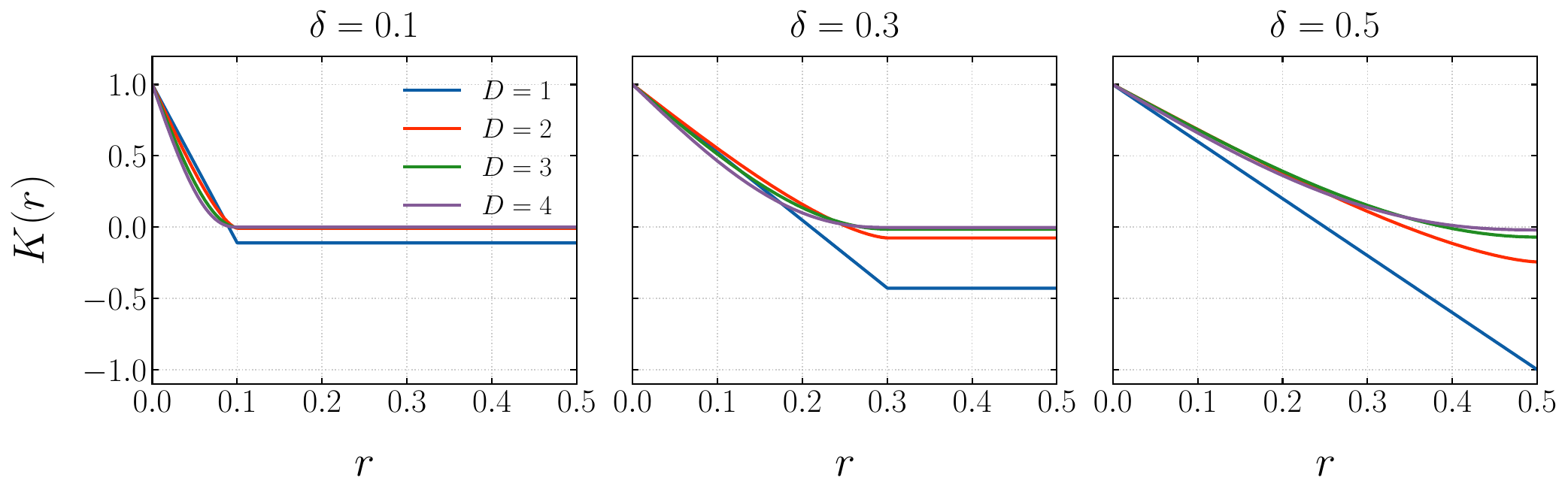}
    \caption{The kernels \eqref{eq:hebbiankernel} $K(r)$ are plotted for flat torus $\mathbb T_D$ in $D=\{1,2,3,4\}$ dimensions, as a function of the periodic distance $r=d_g(\mathbf x,\mathbf y)$, for three different values of $\delta=\{0.1,0.3,0.5\}$, the diameter of the topological ball $B_\delta$.}
    \label{fig:kernels}
\end{figure}\\
The mathematical characterization of our intuition about the $\bb \eta$ fields acting as receptive fields is based on a simple binary topological property. We first assign to each neuron a $D-$dimensional ball $B_\delta (\mathbf x)$, of diameter $\delta$, centered at the neuron's position $\mathbf x$; then, we check if a given different neuron, at position $\mathbf z$, lies within this ball or not. Depending on this condition, we associate two different values to the receptive field $\eta(\mathbf x, \mathbf z)$: $g^{-1}_{\delta}$ in the first case, $-g_{\delta}$ in the other case. Mathematically we have:
\begin{equation}\label{eq:receptmaps}
    \eta(\mathbf x, \mathbf z)=g_{\delta}^{-1} \mathbb I_{B_\delta (\mathbf x)}(\mathbf z) - g_{\delta} (1- \mathbb I_{B_\delta (\mathbf x)}(\mathbf z)),
\end{equation}
where $\mathbb I_{B_\delta (\mathbf x)}(\mathbf z)$ is the indicator function inside the ball $B_\delta (\mathbf x)$ of diameter $\delta$ centered on $\mathbf x$. 
The use of a single parameter $g_\delta$ for both topological states is not an independent assumption: it follows from the normalization of the receptive field, which we impose as:
\begin{subequations}
\begin{align}\label{eq:firstmoment1}
    &\int_{\mathcal{M}} d\mu(\mathbf z) \ \eta(\mathbf x, \mathbf z)=0,\\
    &\int_{\mathcal{M}} d\mu(\mathbf z) \ \eta^2(\mathbf x, \mathbf z)=V. \label{eq:firstmoment2}
\end{align}
\end{subequations}
Equation \eqref{eq:firstmoment1} fixes the ratio between the two values of the field, and \eqref{eq:firstmoment2} then holds automatically. One obtains $g_{\delta}$ in terms of the volume of the balls $B_{\delta}$:
\begin{equation}
    g^2_\delta = \frac{\sigma_\delta}{1-\sigma_\delta}, \quad \sigma_\delta=\frac{V_{B_{\delta}}}{V}.
\end{equation}
The latter quantity, $\sigma_\delta$, is the ratio between the volume of the $\delta-$ball $B_{\delta}$ (which obviously scales as $V_{B_{\delta}} \propto \delta^D$) and the volume of the compact manifold $V$.\\
The kernel \eqref{eq:HK} can be computed from the definition of receptive fields, \eqref{eq:receptmaps}, and reads
\begin{align}\label{eq:hebbiankernel}
    K(\mathbf x,\mathbf y)=g^2_\delta \left[\frac{S(\mathbf x,\mathbf y)}{\sigma^2_\delta V} 
    -1\right],
\end{align}
where $S(\mathbf x,\mathbf y)$ is the volume of the intersection of the two $\delta$-balls centered at $\mathbf x$ and $\mathbf y$, respectively. 
On homogeneous manifolds (which can be heuristically characterized as spaces of constant curvature, such as the sphere and the torus, but we will give a precise characterization later in the text) the intersection volume is a function of the intrinsic geodesic distance between the two anchor points on the manifold, $d_g(\mathbf x,\mathbf y)$. This allows us to write $S(\mathbf x,\mathbf y)=S(d_g(\mathbf x,\mathbf y))$, and it vanishes identically when the geodesic distance satisfies $d_g(\mathbf x,\mathbf y) \ge \delta$. The kernel profile on the flat $1D$ and $2D$ tori is shown in Fig. \ref{fig:kernels}, for different values of $\delta$. With the normalization \eqref{eq:firstmoment2} one has $K(0)=1$, as for the cosine kernel of the BT model, so that the two kernels are directly comparable. Unlike the cosine kernel, however, \eqref{eq:hebbiankernel} has a cusp at the origin, so that $K'(0)\neq0$ and the embedding $\mathbf x\mapsto\bb\eta(\mathbf x)$ is not locally isometric in the sense of \eqref{eq:kernelsisometry}. This is a feature of the discontinuous indicator fields chosen here for their analytic convenience, not of the HFN framework: smooth fields $\bb\eta$ give kernels with $K'(0)=0$. The kernel remains a function of $d_g$ on homogeneous manifolds, and the free energy of Sec. \ref{sec:HFNeq} depends on the kernel only through its spectrum, making our HFN framework agnostic about the actual choice of $\bb \eta$ in eq. \eqref{eq:receptmaps}.
\paragraph{Spectral properties of Hebbian kernels on homogeneous Riemannian Manifolds.}
We analyze here the spectral properties of the Hebbian kernel \eqref{eq:HK} on homogeneous Riemannian manifolds. 
This particular class of spaces is defined by the existence of an isometry symmetry group $\text{Iso}(\mathcal M)$, \ie a group of transformations that preserves distances. The isometry group is characterized by the following property: for any two points $\mathbf x,\mathbf y \in \mathcal M$, there exists a transformation $\phi\in \text{Iso}(\mathcal M)$, such that $\mathbf y = \phi(\mathbf x)$. An important result for our derivation is that, if the group of isometric transformations commute with the receptive fields, \ie $[\phi,\bb \eta]=0$, then the eigenfunctions associated with the isometric symmetry are also eigenfunctions of the receptive fields $\bb \eta$. This is equivalent to the following condition:
\begin{align}
    \eta(\mathbf x,\mathbf y)=\eta(\phi(\mathbf x),\phi(\mathbf y)) \iff \mathbb I_{B_\delta (\mathbf x)}(\mathbf y)=\mathbb I_{B_\delta (\phi(\mathbf x))}(\phi(\mathbf y)) 
\end{align}
which is trivially true as long as the isometry transformations $\phi$ preserve distances on $\mathcal M$ (by definition), \ie $d_g(\mathbf x,\mathbf y)=d_g(\phi(\mathbf x),\phi(\mathbf y))$.\\
The most prominent examples of homogeneous manifolds for place and grid cells are the torus and the sphere, \cite{di2025role}.
We are interested, in particular, in deriving the statistical mechanical equilibrium properties of HFNs on the flat torus, due to its relevance in biological applications and the fact that it constitutes a simple and well-known "benchmark" manifold where the properties of CANNs are tested.
The isometry group acting on the torus is given by translations; hence, by construction, the receptive fields $\bb \eta$ (and the kernel itself) can be written as $\eta(\mathbf x,\mathbf x')=\eta(\mathbf x-\mathbf x')$. 
Hence, the eigenvectors of the kernel coincide with the eigenvectors of the translational operator, \ie the plane waves $e^{i\mathbf k_{\mathbf n} \cdot \mathbf x }$.\\
In order to compute the eigenvalues of the kernel we rewrite the Hebbian decomposition in eq. \eqref{eq:HK} as
\begin{align}
    K(\mathbf x,\mathbf x')=K(\mathbf x-\mathbf x')=\int_{\mathcal M} d\rho(\mathbf z) \ \eta(\mathbf x -\mathbf z) \eta(\mathbf x'-\mathbf z).
\end{align}
The set of eigenvalues is discrete, \ie $\lambda_{\mathbf n}$, with $\mathbf n \in \mathbf Z$, and it is computed as follows
\begin{align}\label{eq:eigenvals}
    \lambda_{\mathbf n} = \hat K(\mathbf k_{\mathbf n})=\int_\mathcal M d\mu(\mathbf r) \ K(\mathbf r)\ e^{-i\mathbf k_{\mathbf n} \cdot \mathbf r }=\frac{1}{V}\left|\hat{\eta}(\mathbf k_{\mathbf n})\right|^2,
\end{align}
where $\left|\hat{\eta}(\mathbf k_{\mathbf n})\right|^2=\hat{\eta}(\mathbf k_{\mathbf n}) \hat{\eta}^*(\mathbf k_{\mathbf n})$ is the squared magnitude of the Fourier transform of the receptive field, which is given by
$\hat{\eta}(\mathbf k_{\mathbf n})=\int_\mathcal M d\mu(\mathbf r) \ \eta(\mathbf r)\ e^{-i\mathbf k_{\mathbf n} \cdot \mathbf r}$.
Hence the problem of finding the eigenvalues of the Hebbian kernel is equivalent to computing the Fourier transform of the receptive fields. 
Notice that, on manifolds characterized by periodic boundaries, \ie the $D-$dimensional flat torus $\mathbb T_D=[0,L]^{\otimes D}$, the wavenumber $\mathbf k_{\mathbf n}$ is simply $\mathbf k_{\mathbf n}=\frac{2\pi}{L} \mathbf n$, and, by virtue of the definition \eqref{eq:receptmaps}, we derive that the first eigenvalue of the kernel is null, \ie $\lambda_0=\frac{1}{V}\left|\hat{\eta}(\mathbf 0)\right|^2=0$. This follows from the fact that the maps are balanced by virtue of their definition, namely $\hat{\eta}(\mathbf 0)=\int_\mathcal M d\mu(\mathbf r) \ \eta(\mathbf r)=0$. This is an important result, since the first eigenvalue is associated with the uniform eigenstate: a dominant, positive value of $\lambda_0>0$, would result in the neuronal dynamics giving rise to a spatially uniform state with no information content. Instead, since the first non-null eigenvalues are those for $\lvert\mathbf n\rvert>0$, the states that are produced by the system are spatially localized. On the torus, the first non-null eigenvalues are associated with wavelengths that occupy half-width of the linear size $L$ of the space $\mathcal M$, that is $\sim L/2$; these are the same states that dominate in the BT model. \\

Notice that, defining kernels as functions of the geodesic distance $d_g$ on $\mathcal M$ can lead to mathematical inconsistencies, in particular the breaking of global PSD for exponential kernels, such as those having the form $K\sim e^{-\alpha d_g^2}$, \cite{feragen2015geodesic}.
The HFN kernel is not affected by this problem. Our kernel \eqref{eq:hebbiankernel} is not postulated as a function of $d_g$ but arises from the functional inner product \eqref{eq:HK}: by virtue of Hilbert space properties, any kernel constructed as a volume-normalized inner product of real-valued functions is PSD, regardless of the geometry and topology of the underlying manifold. It is a function of $d_g$ only on homogeneous manifolds, as a consequence of the invariance of the receptive fields under $\mathrm{Iso}(\mathcal M)$. Moreover, since the receptive fields are localized in a ball of diameter $\delta$, the interactions are local provided that $\delta$ is smaller than the curvature radius and the injectivity radius of $\mathcal M$. All explicit results below are obtained on flat tori with $\delta\le L/2$.

\section{Equilibrium properties of Hebbian Field Networks}\label{sec:HFNeq}
The aim of this section is to derive and investigate the equilibrium properties of HFNs by computing the quenched free energy of the model with the Replica Trick. This is possible under two main hypotheses: first, by virtue of detailed balance, the model admits an energy function (the Hamiltonian) that enable sampling states from a Boltzmann-Gibbs distribution, as already discussed in Section \ref{sec:first}; second, we assume that the model admits a high-load configuration and it is therefore able to store multiple independent sets of coordinates of neurons (charts) over the same tuning manifold $\mathcal M$. 
As is standard in the AGS theory \cite{AGS}, we assume that in the retrieval regime, \ie the regime where such coherent states are formed and possibly stable, the background noise produced by the crosstalk between the other charts self-averages in the thermodynamic limit, such that the free energy does not explicitly depend on the particular choice of the coordinates of neurons in each chart, but only on the statistical properties of the underlying distribution $\rho$.
Under this hypothesis, computing the quenched free energy would retain information about the maximum number of charts that the model can store without destroying its ability to form and sustain coherent states.\\
Motivated by our previous discussion in Sec. \ref{sec:HFN}, we assume that the coordinates of neurons on the manifold, $\{\mathbf x_i\}_{i=1,\dots,N} \in \mathcal M$, which constitute the anchor points of the associated receptive fields in each chart, are \emph{i.i.d.} variables sampled according to $\rho(\mathbf x)$, as defined in eq. \eqref{eq:pdf}. We are therefore able to define the expectation over the fields $\bb \eta$, which is intended to be an average over all possible centers on all possible charts $\mu=1,\dots,P$, defined as follows
\begin{align}
    &\expect \glr{f\lr{\{\bb \eta^\mu_i\}^{\mu=1,\dots,P}_{i=1,\dots,N}}}=\slr{\prod_{\mu=1}^P\prod_{i=1}^N \int_{\mathcal M} d\rho(\mathbf x^\mu_i)}f\lr{\{\bb \eta^\mu_i\}^{\mu=1,\dots,P}_{i=1,\dots,N}}
\end{align}
From the latter definition, the orthogonality relations follow:
\begin{subequations}
\begin{align}\label{eq:unitarymaps1}
    &\expect \glr{\bb \eta^\mu_i}=
    0\\ \label{eq:unitarymaps2}
    &\expect \glr{\bb \eta^\mu_i \cdot \bb \eta^\nu_j}=
    V\delta_{ij}    \delta_{\mu\nu}
\end{align}
\end{subequations}

\paragraph{Quenched Free Energy and Multi-Charts Model with Boolean Neurons.}
In this paragraph, we introduce the Hamiltonian of the HFN, the order parameters and we compute the quenched free energy with the Replica Trick under the Replica Symmetry ansatz. The equilibrium properties of the system are then derived by solving the saddle-point (also known as self-consistency) equations that minimize the free energy. 
We test the ability of the model to sustain coherent states when the system stores multiple independent charts \ie $\{\mathbf x^\mu_i\}^{\mu=1,\dots,P}_{i=1,\dots,N}$. Depending on the scale of $P$, we identify two different operating regimes: low-load, where $P\sim \mathcal O(1)$ and high-load, where $P\sim \mathcal O(N)$. Investigating the low-load regime allows us to derive the fundamental properties of the bare coherent states formed by the network, such as their spatial profile and width as a function of the control parameters. In the high-load regime, by contrast, we investigate the critical capacity of the model, $\alpha_c=\lim_{N\to \infty} P/N$, the phase diagram, and the associated phase transitions predicted by the theory.\\
In the high-load regime the synaptic matrix is expressed as a linear superposition of interaction kernels across statistically independent maps:
\begin{align}\label{eq:HFN_J}
    J_{ij}=\frac{1}{V} \sum_{\mu=1}^P
    \bb \eta^\mu_i \cdot \bb \eta^\mu_j \ ,
\end{align}
where each receptive field, indexed by $\mu=1,\dots,P$, is associated with a different chart, \ie $\bb \eta^\mu_i=\eta(\cdot,\mathbf x_i^\mu)$. 
In the following, we assume a simplified picture of neurons, coded by Boolean variables $\mathbf s = \{s_i\}_{i=1,\dots,N}=\{0,1\}^N$, which depict whether a neuron is active or quiescent. We are now finally able to define the Hamiltonian of the model as
\begin{align}
    H(\mathbf s; \bb \eta)=-\frac{1}{2NV}\sum_{\mu=1}^P\sum_{i,j=1}^{N} \bb \eta^\mu_i \cdot \bb \eta^\mu_j\: s_i s_j + \frac{\lambda}{N}\sum_{i,j=1}^{N} s_i s_j \ ,
\end{align}
where $\lambda \geq 0$ parametrizes the strength of the global uniform inhibition. The quenched free energy is defined as the quenched average over the coordinates of neurons in each chart in the thermodynamic limit:
\begin{align}
    f=-\beta^{-1}\lim_{N\to \infty}\frac{1}{N}\expect \ln Z_N \ ,
\end{align}
where, for Boolean neurons, we can write the partition function $Z_N$ as
\begin{align}
    Z_N=\sum_{\{s_i\}} e^{-\beta H(\mathbf s; \bb \eta)}=\lr{\prod_{i=1}^N \sum_{s_i=\{0,1\}}} e^{-\beta H(\mathbf s; \bb \eta)} \ .
\end{align}
Direct evaluation of this quantity is challenging because the quenched average $\expect$ has to be computed on the logarithm. This well-known mathematical difficulty is bypassed by resorting to the Replica Trick, which interchanges the order of the expectation operator and the logarithm at the cost of evaluating the replicated partition function $\expect Z_N^n$ over $n$ identical replicas $\{s_i^a\}_{i=1,\dots,N}^{a=1,\dots,n}$. The quenched free energy is then formally written as
\begin{align}\label{eq:RT}
    f=-\beta^{-1}\lim_{N\to\infty}\lim_{n\to0}\frac{\ln\expect Z_N^n}{nN}.
\end{align}
The system has two order parameters: the \emph{replica overlap} $q_{ab}$ and the local \emph{Hebbian fields} $\mathbf y^\mu=y^\mu(\mathbf x)$, defined as follows
\begin{align}
    q_{ab} &= \frac{1}{N}\sum_{i=1}^N s^a_i s^b_i\\
    y_a^\mu(\mathbf x) &= \frac{1}{N}\sum_{i=1}^N \eta^\mu_i (\mathbf x) s^a_i\label{eq:hebbianfieldOP}
\end{align}
The replica overlap measures the correlations among different replicas; notice that, given the Boolean nature of neurons, the diagonal overlap $q_{aa}=\frac{1}{N}\sum_{i=1}^N (s^a_i)^2=\frac{1}{N}\sum_{i=1}^N s^a_i$ is equal to the global magnetization of the network, \ie the global average activity level of neurons.\footnote{Notice that, for Ising spins-like neurons, \ie $\{\sigma_i\}_{i=1,\dots,N}=\{\pm 1\}^N$, the diagonal replica overlap is simply $q_{aa}=1$.}
The Hebbian field $y_a^\mu(\mathbf{x})$ measures the spatial overlap between the neural activity pattern $\mathbf{s}^a$ and the local distribution of neurons in chart $\mu$ at position $\mathbf{x}$. If the activity is uncorrelated with chart $\mu$, the field vanishes everywhere: $y_a^\mu(\mathbf{x})=0$ for all $\mathbf{x} \in \mathcal{M}$. Conversely, when the activity condenses along chart $\mu$, the Hebbian field acquires a non-zero profile $y_a^\mu(\mathbf{x}) > 0$. This order parameter plays the same role as the Mattis magnetization in the Hopfield model or the population vector in the Battaglia-Treves model, with the crucial difference that in the HFN it is a scalar field over $\mathcal{M}$, rather than a vector.
In the RS regime, as standard in replica theory, we assume that the replica overlap is parametrized by the diagonal and off-diagonal parts, while assuming a uniform Hebbian field across each replica:
\begin{align}
    &q_{ab}=q_1 \delta_{ab} + q_2 (1-\delta_{ab})\\
    &y_a^\mu(\mathbf x) = y^\mu(\mathbf x)
\end{align}
The detailed derivation of the RS free energy is provided in Appendix \ref{app:RT}; here we present the final result on the flat torus $\mathcal M=\mathbb T_D$:
\begin{align}\label{eq:RSf}
    \nonumber
    f_{RS}(q_1, q_2, \mathbf y; \beta, \lambda)&=-\lambda q_1^2 + \frac{1}{2}\int_{\mathcal{M}}d\rho(\mathbf{x})\ y(\mathbf x)^2 
    +\frac{\alpha}{2}\sum_{\mathbf n \in \mathbb Z^D}\kappa_{\mathbf n}\frac{q_1 -\beta\kappa_{\mathbf n}(q_1-q_2)^2}{\lr{1-\kappa_{\mathbf n} \beta(q_1-q_2)}^2} +\frac{\alpha}{2\beta}\sum_{\mathbf n \in \mathbb Z^D} \ln \lr{1-\beta \kappa_{\mathbf n} (q_1-q_2)}\\
    &-\frac{\alpha q_2}{2}\sum_{\mathbf n \in \mathbb Z^D}\frac{\kappa_{\mathbf n}}{1-\kappa_{\mathbf n}\beta(q_1-q_2)}
    -\frac{1}{\beta}\int_{\mathcal M} d\rho(\mathbf x) \int Du\ \ln \lr{1+\exp\lr{\beta h(\mathbf x, u)}}
\end{align}
with the internal field $h(\mathbf x, u)$ given by:
\begin{equation}\label{eq:hfield}
    h(\mathbf x, u)=-2\lambda q_1
    +\frac{\alpha}{2}\sum_{\mathbf n  \in \mathbb Z^D}\frac{\kappa_{\mathbf n}}{1-\kappa_{\mathbf n}\beta(q_1-q_2)}
    +\int_{\mathcal M}d\rho(\mathbf z)\ y(\mathbf z) \mathbf \eta(\mathbf x, \mathbf z)
    +u\ \sqrt{\alpha q_2\sum_{\mathbf n  \in \mathbb Z^D}\slr{\frac{\kappa_{\mathbf n}}{1-\kappa_{\mathbf n}\beta(q_1-q_2)}}^2},
\end{equation}
where $u\in \mathcal N(0,1)$ a standard Gaussian variable integrated in the last term of eq. \eqref{eq:RSf} with the Gaussian measure $D u=\frac{1}{\sqrt{2\pi}} e^{-u^2/2}$ and $\{\kappa_{\mathbf n}\}_{\mathbf n\in \mathbb Z^D}$ the set of eigenvalues of the kernel normalized to the volume $V$ of the manifold $\mathcal M=\mathbb T_D$, the flat $D-$dimensional torus, \ie $\kappa_{\mathbf n}=\lambda_{\mathbf n}/V$. Notice, however, that the RS free energy \eqref{eq:RSf} holds on any homogeneous Riemannian manifold $\mathcal M$ if we replace the Fourier spectrum $\{\kappa_{\mathbf n}\}$ with the spectrum of the kernel $K$ on that manifold, with the corresponding degeneracies. As a check, for the cosine fields $\eta=\sqrt2\cos(x-z)$ on the circle, whose only non-zero eigenvalues are $\kappa_{\pm1}=1/2$, eqs. \eqref{eq:RSf},\eqref{eq:hfield} reduce to the RS free energy of the BT model with embedding dimension $d=D+1=2$ \cite{Centonze2025Analytical}, up to a redefinition of the inhibition parameter.\\
To determine the equilibrium values of the order parameters, we perform a saddle-point extremization of $f_{RS}$, yielding the following self-consistency equations:
\begin{subequations}\label{eq:system}
    \begin{align}
    q_1&=\int Du\int
    d\rho(\mathbf x) \ \sigma\left(\beta h(\mathbf x, u)\right),\\
    q_2&=\int Du\int
    d\rho(\mathbf x) \ \sigma^2\left(\beta h(\mathbf x, u)\right),\\
    y(\mathbf z)&=\int Du\int
    d\rho(\mathbf x) \ \eta(\mathbf x, \mathbf z) \ \sigma\left(\beta h(\mathbf x, u)\right),
    \end{align}
\end{subequations}
where $\sigma(t)=\lr{1+e^{-t}}^{-1}$ is the sigmoid or logistic function.
In the low-load regime, where the model stores only one chart over the manifold $\mathcal M$, \ie $P=1$, we can take the limit of $\alpha\to 0$ in eqs. \eqref{eq:RSf},\eqref{eq:hfield}, which leads to the following simplified self-consistency equations:
\begin{subequations}\label{eq:low-load}
    \begin{align}
    q_1&=\int
    d\rho(\mathbf x) \ \sigma\left[\beta\left( -2\lambda q_1
    +\int_{\mathcal M}d\rho(\mathbf z)\ y(\mathbf z) \eta(\mathbf x, \mathbf z)\right)\right],\\
    y(\mathbf z)&=\int
    d\rho(\mathbf x) \ \eta(\mathbf x, \mathbf z) \ \sigma\left[\beta\left( -2\lambda q_1
    +\int_{\mathcal M}d\rho(\mathbf z)\ y(\mathbf z) \eta(\mathbf x, \mathbf z)\right)\right].
    \end{align}
\end{subequations}

\begin{figure}
    \centering
    \includegraphics[width=0.3\linewidth]{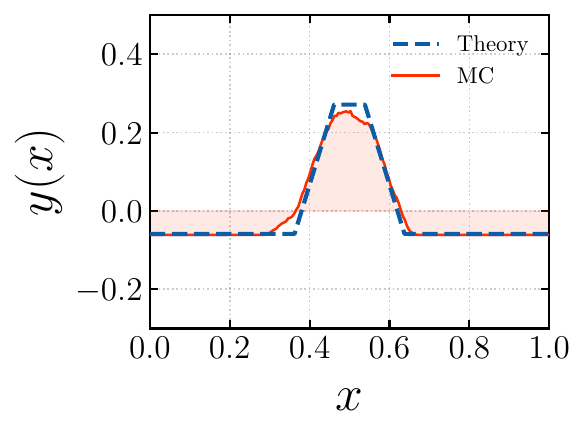}
    \includegraphics[width=0.3\linewidth]{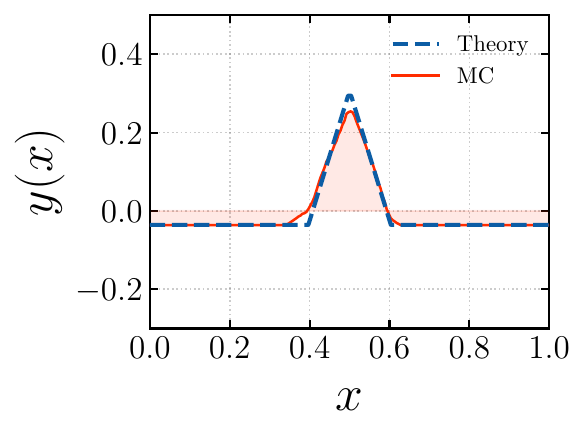}
    \includegraphics[width=0.3\linewidth]{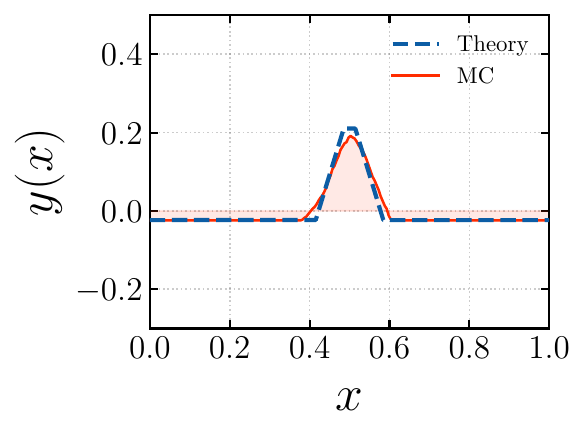}
    \includegraphics[width=0.3\linewidth]{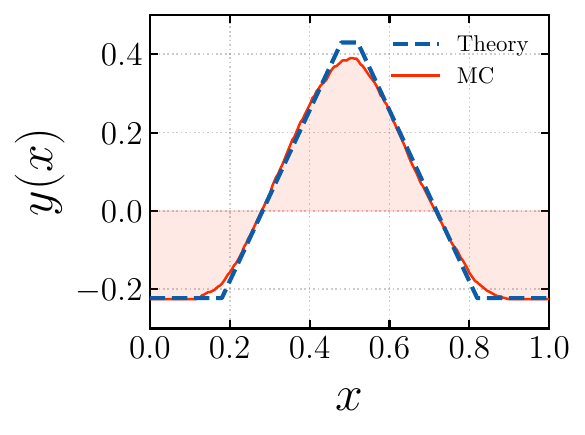}
    \includegraphics[width=0.3\linewidth]{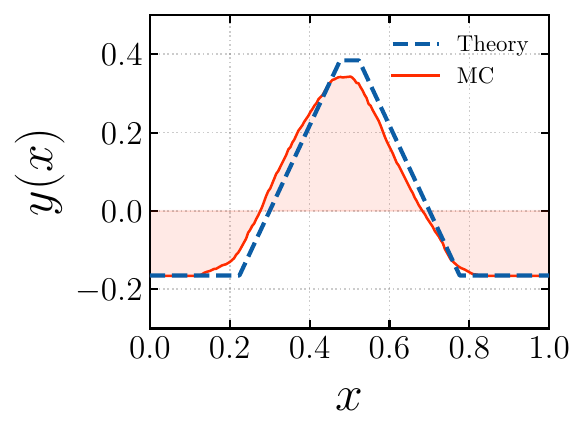}
    \includegraphics[width=0.3\linewidth]{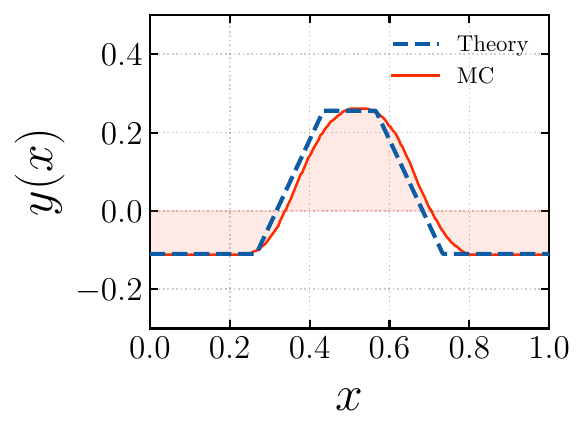}
    \caption{Coherent spatial states in the retrieval phase appear as localized excitations of neuronal activity on the toroidal manifold $\mathbb T_1$. We show the Hebbian field order parameter \eqref{eq:hebbianfieldOP} evaluated at low temperature ($\beta=10^4$), comparing numerical simulations (orange shaded region) with theoretical predictions (dashed blue lines). The width and amplitude of these states depend on the global inhibition $\lambda$ and the receptive field width $\delta$. For increasing values of $\lambda=0.1, 0.2, 0.3$ (left to right), the excitation width decreases down to its minimum value set by $\delta=0.1, 0.3$ (top and bottom panels, respectively). Theoretical predictions, obtained by numerically solving the low-load self-consistency equations \eqref{eq:low-load}, agree well with MCMC simulations performed with $N=1000$ neurons.}
    \label{fig:peaks}
\end{figure}

\begin{figure}
    \centering
    \includegraphics[width=0.4\linewidth]{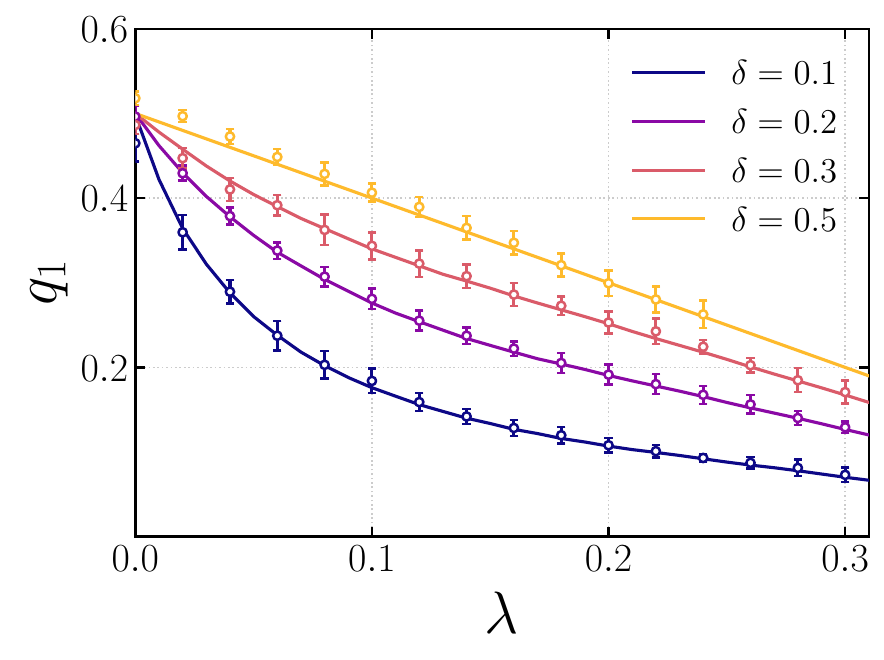}
    \includegraphics[width=0.4\linewidth]{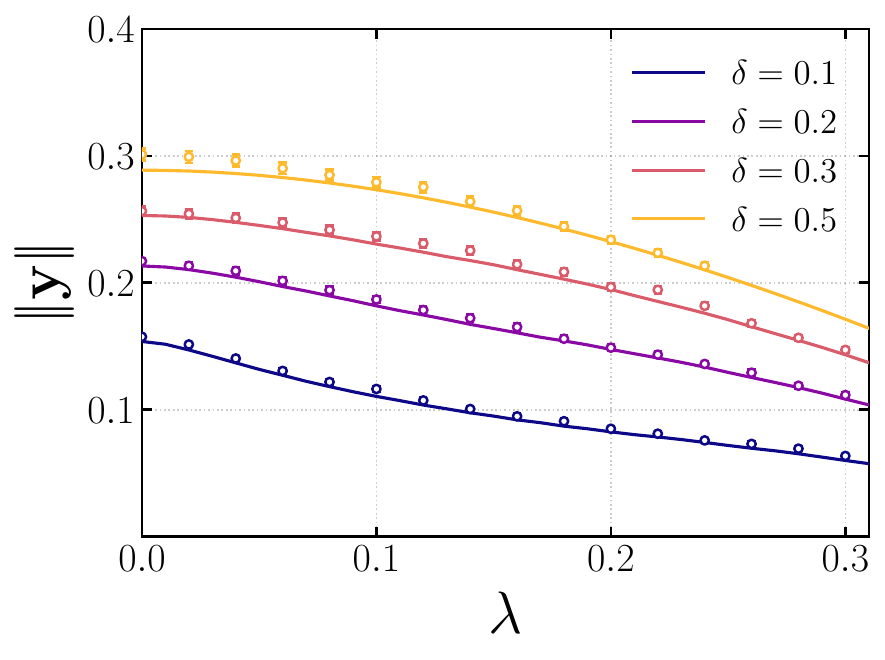}
    \caption{The profile of the self-overlap $q_1$ (\emph{left}) and the norm of the Hebbian field $\Vert y(\mathbf{x}) \Vert$ (\emph{right}) as a function of the global inhibition strength parametrized by $\lambda$ in the low-load regime. Each curve is relative to a different choice of the width $\delta$ of the receptive fields, in accordance to the color-code shown in the legend, while $L=1$ is fixed and the same in each plot. Theoretical predictions are in accordance with numerical MCMC simulations, represented by the dots and the relative error-bands, result of a sample of $N_{samples}=100$ independent runs of a network with $N=1000$ and $P=1$ stored map.}
    \label{fig:low-load-profiles}
\end{figure}

\subsection{Applications: the case of the $1D$ torus $\mathbb T_1$}
On the $1D$ flat torus $\mathbb T_1=[0,L]$, the receptive fields and the kernel take the explicit form
\begin{subequations}\label{eq:1dtorus}
\begin{align}
    &\eta(r)=g_\delta^{-1} \Theta\left(\frac{\delta}{2}-r\right) - g_\delta \Theta\left(r-\frac{\delta}{2}\right),\\
    &K(r) = g_\delta^2 \slr{\frac{S(r)}{\sigma_\delta^2 L} -1},\label{eq:1dtorusK}\\
    &S(r)=(\delta-r)\Theta(\delta-r),\\
    &g_\delta^2=\frac{\sigma_\delta}{1-\sigma_\delta}, \quad \sigma_\delta=\frac{\delta}{L},
\end{align}
\end{subequations}
where $r=\text{min}\lr{|x-y|, L - |x-y|}$ is the periodic distance in one dimension, formally the geodesic distance. The kernel eq. \eqref{eq:1dtorusK}, shown in Fig. \ref{fig:kernels} (\emph{red} lines) for various values of $\delta$, takes on a triangular shape, the result of the convolution of two squared receptive fields. The kernel is responsible for excitatory interactions in the region where it has positive support, and inhibitory interactions elsewhere; the scale of the excitatory component is set by $\delta$ as expected.
We are able to compute the eigenvalues of the kernel \eqref{eq:1dtorusK} which, according to eq. \eqref{eq:eigenvals}, read
\begin{align}\label{eq:lambda1d}
\kappa_n = 
\begin{cases}
	0,& n = 0,\\
	g_\delta^2 \sinc^2\left(\frac{\delta\lvert k_n\rvert }{2}\right), & \lvert n\rvert \geq 1.
	\end{cases}
\end{align}
where $\sinc(x)=\frac{\sin x}x$ and $\lvert k_n\rvert=\frac{2\pi}{L} \lvert n\rvert$. We first analyze the geometric form of the retrieval state in the low-load regime, where the model stores a single chart: at low temperatures ($T = \beta^{-1}$), the system resides in the Retrieval phase (R), where equilibrium states manifest as localized spatial excitations of neuronal activity, characterized by a positive Hebbian field magnitude $|y(x)|>0$. In particular, the exact profiles of $y(x)$ are obtained numerically by solving the equations \eqref{eq:low-load} on the spatially discretized torus $\mathbb T_1$ (with a grid of $M=1000$ points), and compared with MC simulations, for various combinations of $\lambda$ and $\delta$, as shown in Fig.~\ref{fig:peaks}. Notice the triangular shape of such profiles, which also extend to negative values: the Hebbian field $y(x)$ is, in fact, the sum of the receptive fields of active neurons, which take negative values outside the receptive ball of diameter $\delta$. However, $\delta$ is not the only parameter that fixes the width of such coherent states, the other being the global inhibition strength $\lambda$: it regulates the global activity level of the network, switching off the neurons that weakly interact with the center of the coherent state. In particular, low values of $\delta$ weaken the interactions among neurons, making possible to fine-tune the global inhibition in order to decrease the width of the coherent state without breaking the Retrieval phase.\\
On flat manifolds, the width of the coherent state is directly quantified by $q_1$: for Boolean neurons, the overall activity level (magnetization) of the network, $q_1 = \frac{1}{N}\sum_i s_i$, corresponds to the relative volume (or spatial width in $1D$) occupied by the bump. The retrieval profiles, shown in Fig.~\ref{fig:low-load-profiles}, confirm that smaller states (that is, states that have low values of $q_1$) are easily obtained from small values of $\delta$ and mild values of inhibition levels, while, for higher values of $\delta$, one has to increase $\lambda$ to obtain similar small states. Notice also that, when the system has no external inhibition ($\lambda=0$) the dynamics is driven towards the half-width ($q_1=0.5$) eigenstate associated with the first non-zero eigenvalue (or, in $D>1$ dimensions, the degenerate set of states with $\rvert\mathbf n\rvert=1$) of the kernel, as discussed in the previous section.
As a whole, this picture clearly shows that HFNs are able to produce coherent bumps of activity whose size varies continuously with $\delta$ and $\lambda$.\\

\begin{figure}[!t]
    \centering
    \includegraphics[width=0.65\linewidth]{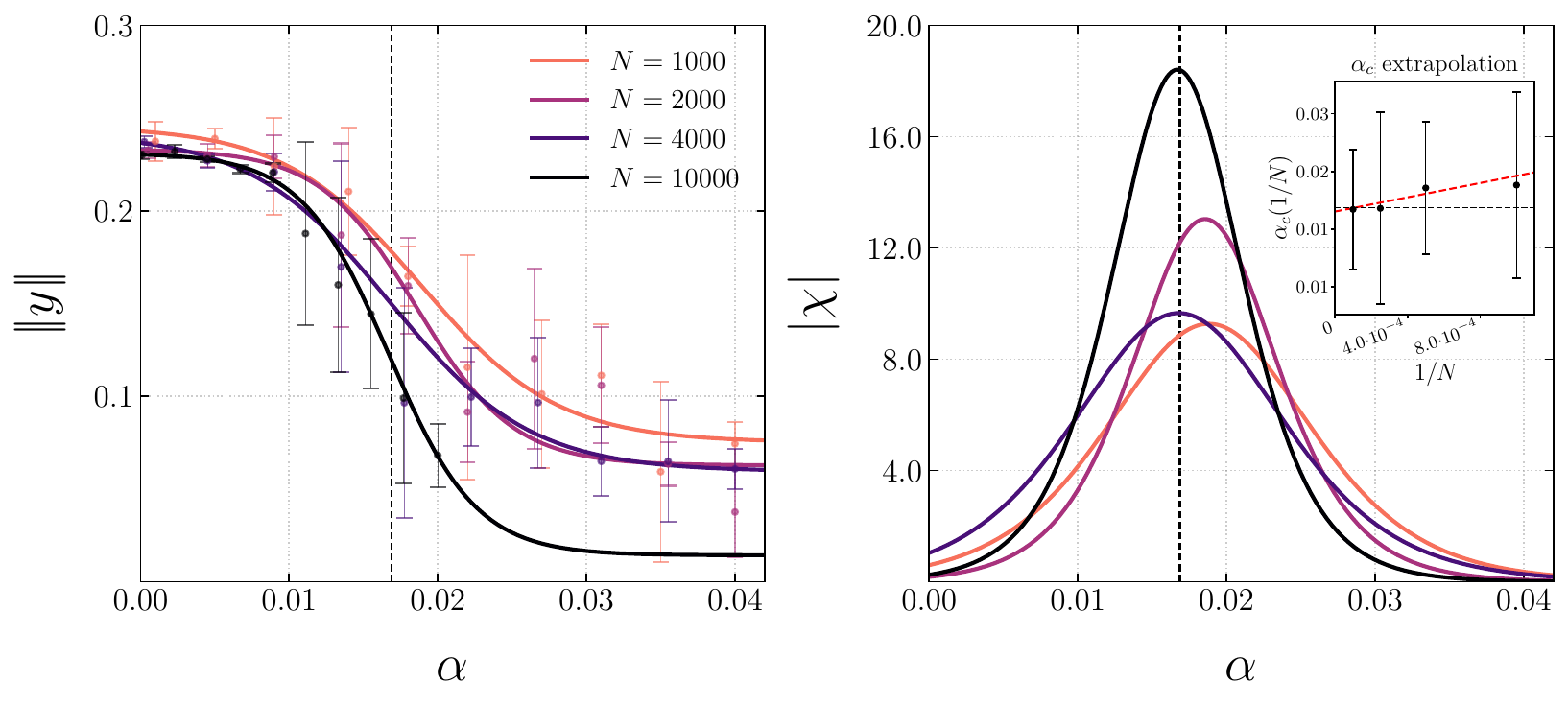}
    \includegraphics[width=0.68\linewidth]{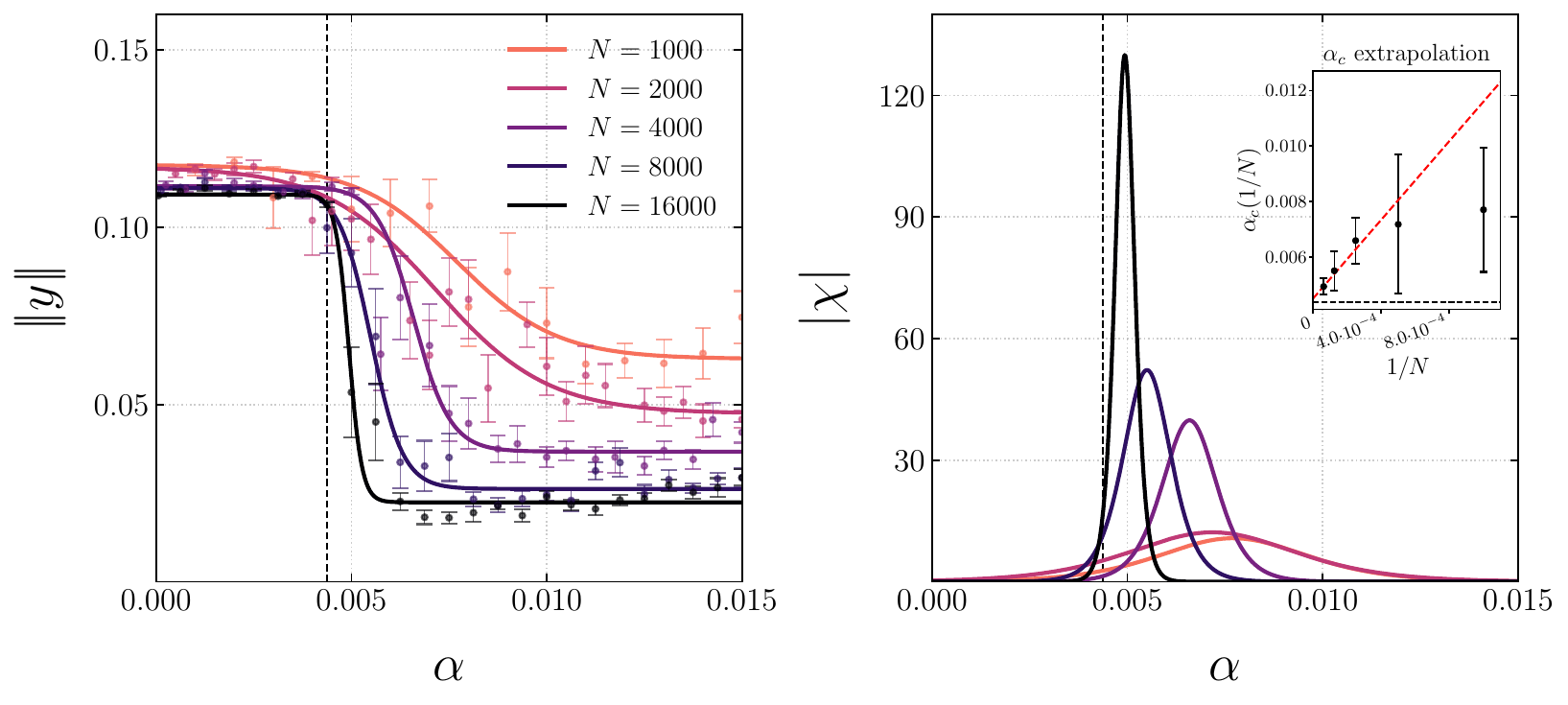}
    \caption{\emph{Top}: MCMC simulations and finite-size scaling (FSS) analysis of the retrieval transition at $\delta=0.3$, $\lambda=0.1$, and $T=0$, compared with the theoretical critical capacity $\alpha_c$.\\
    \emph{Bottom}: MCMC simulations and finite-size scaling (FSS) analysis of the retrieval transition at $\delta=0.4$, $\lambda=0.05$, and $T=0$, compared with theoretical critical capacity $\alpha_c$.}
    \label{fig:MC}
\end{figure}

We now investigate the properties of the model in the high-load regime. This regime is characterized by the presence of several charts, whose interference introduces a new source of neural noise. If the load $\alpha$ is small, a coherent state in one chart appears disordered in other charts and the interference is minimal; for higher values of $\alpha$, however, the energy level of coherent states in one map is not well separated by the energy of coherent states in other maps, since the charts have saturated the capacity of the model. This leads to a phenomenon called crosstalk \cite{MonassonRosay}: the system starts to oscillate in different charts, provided that the thermal noise $T$ is sufficiently high \cite{monasson2015transitions}, or becoming trapped in a frozen metastable state between different charts.
\begin{figure}[!t]
    \centering
    \includegraphics[width=1.\linewidth]{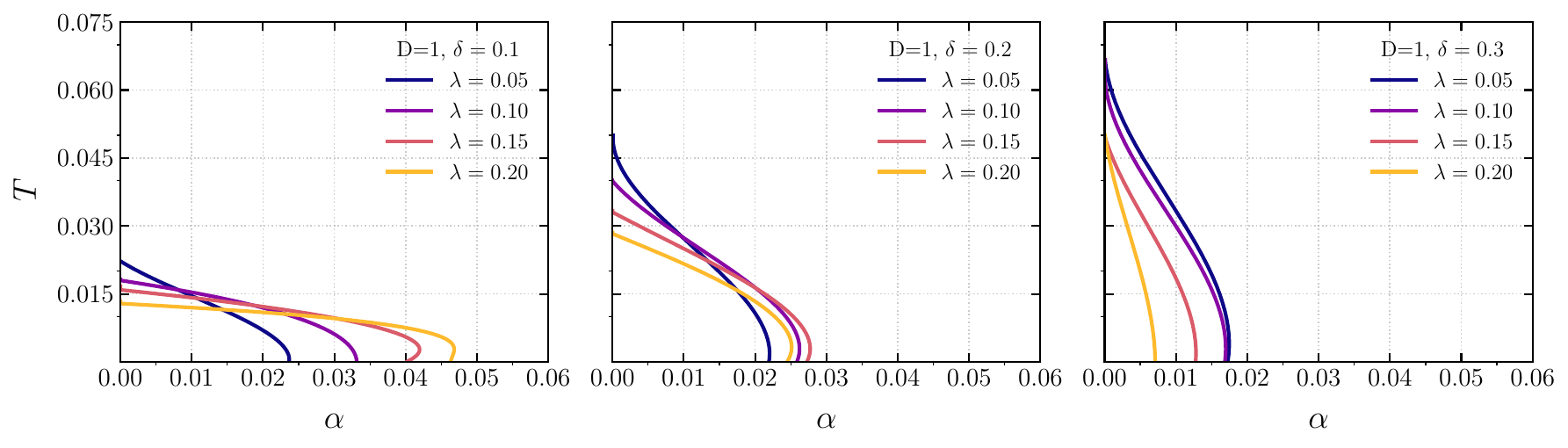}
    \includegraphics[width=1.\linewidth]{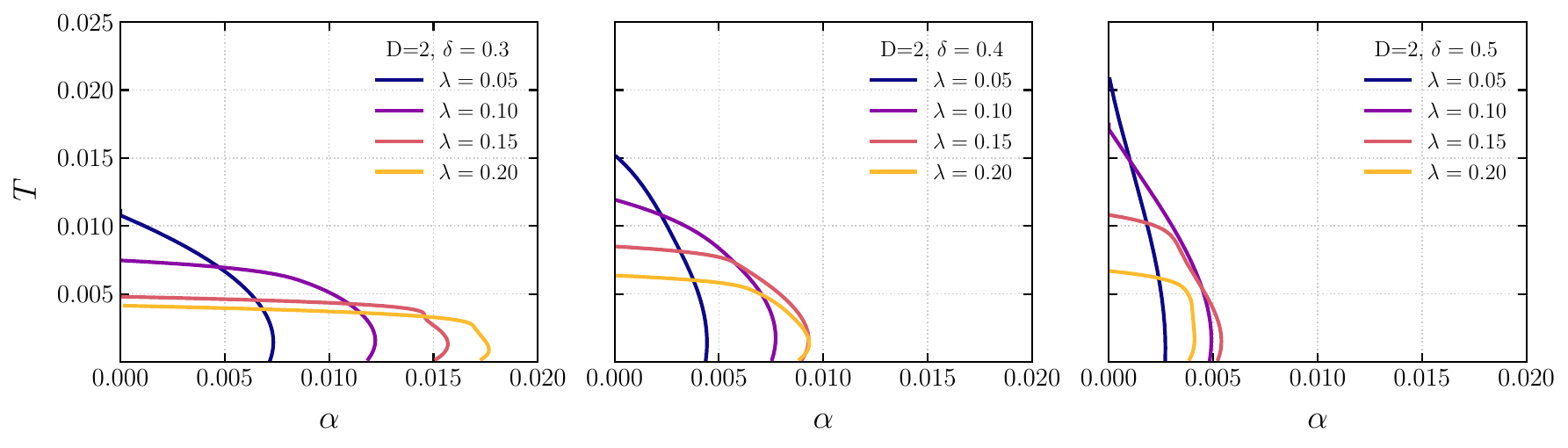}
    \caption{The phase diagrams in the Temperature-load $(T=\beta^{-1},\alpha)$ plane of the Hebbian Field Network on the $1D$ flat torus $\mathbb T_1$ (\emph{top plots}) and the $2D$ torus $\mathbb T_2$ (\emph{bottom plots}), for various values of the receptive field width $\delta$ (from \emph{left} to \emph{right}). The curves parametrize the boundary between the Retrieval phase $R$ (within the area enclosed by the curves), characterized by $\Vert y(\mathbf{x}) \Vert>0,\  q_1>q_2 \gg 0 $, and the Spin-Glass $SG$ phase, characterized by $\Vert y(\mathbf{x}) \Vert=0,\  q_1>q_2 \gg 0 $.}
    \label{fig:PD}
\end{figure}\\
In order to quantify the critical values of the load of the network, \ie $\alpha_c(\beta)$, and the phase diagram of the model, we have to numerically solve the system of self-consistency equations, eqs. \eqref{eq:system}, by discretizing the torus on a grid of $M=1000$ points. The phase diagrams are shown in Fig.~\ref{fig:PD} (\emph{top plots}), for various values of $\delta $ and $\lambda$.
The system features three different thermodynamical phases: the Retrieval phase $R$, characterized by $\Vert y(\mathbf{x}) \Vert>0, \  q_1>q_2 \gg 0 $, the Spin-Glass $SG$ phase, characterized by $\Vert y(\mathbf{x}) \Vert=0,\  q_1>q_2 \gg 0 $, and the Paramagnetic phase $P$, characterized by $\Vert y(\mathbf{x}) \Vert=0,\ q_1=q_2$. We stress that all critical loads reported here are Replica Symmetric estimates: the stability of the RS solution (de Almeida-Thouless line) has not been computed.
Interestingly, above the critical load $\alpha_c$, the states lose their spatial correlation with a singular map and, rather, are correlated with multiple maps at once, a direct indication of the Spin Glass phase. At high temperatures, by contrast, the states are completely uncorrelated with any map and appear disordered: we are in the Paramagnetic phase.\\
Notably, the critical capacity exhibits a non-monotonic dependence on the inhibition parameter $\lambda$ depending on $\delta$. For narrow receptive fields (\eg $\delta=0.1$), increasing $\lambda$ enhances the critical capacity $\alpha_c$, albeit at the cost of reducing the maximum operating temperature of the retrieval phase. Conversely, for broader receptive fields (\eg $\delta=0.3$), increasing $\lambda$ suppresses the memory capacity, eventually destroying the Retrieval phase at high values of global inhibition.\\
These theoretical predictions are validated by MCMC simulations (Fig. \ref{fig:MC} - \emph{top} panel). Specifically, we tested the transition, which is discontinuous at the RS level, at $\delta=0.3$, $\lambda=0.1$, and $T=0$ against the predicted critical capacity $\alpha_c = 0.0168$. A finite-size scaling (FSS) analysis shows that the numerical extrapolation is consistent with the theoretical prediction.

\subsection{Applications: the case of the $2D$ torus $\mathbb T_2$}
\begin{figure}[!t]
    \includegraphics[width=.95\linewidth]{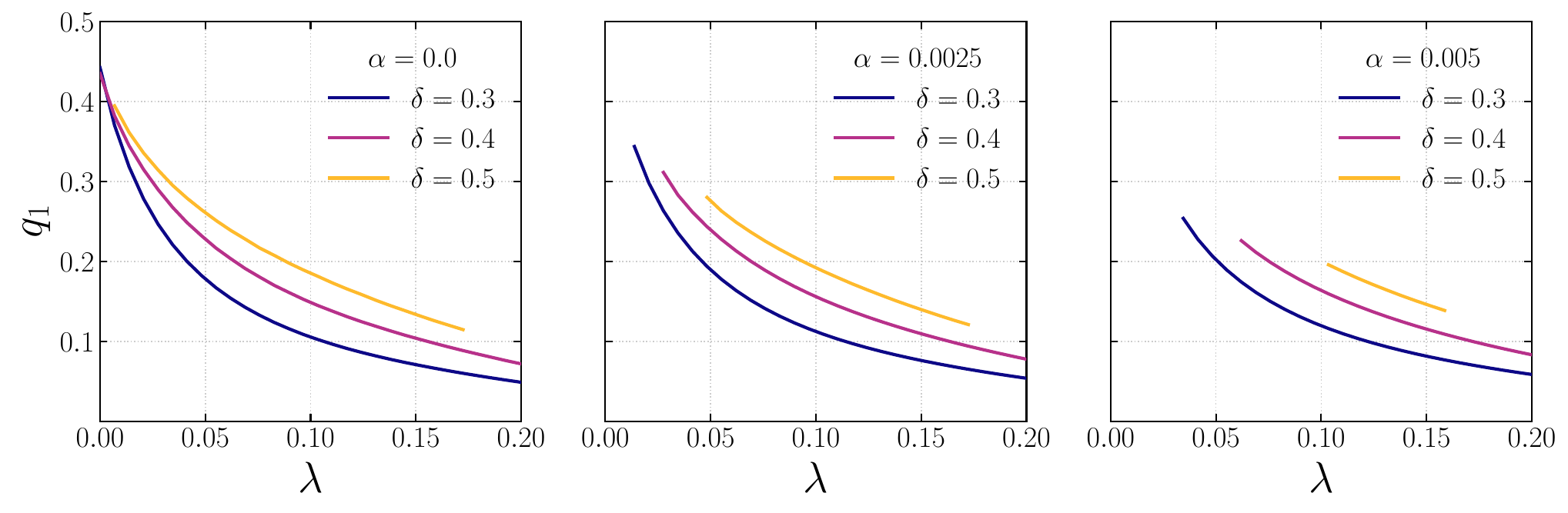}
    \caption{The retrieval profiles in terms of the magnetization $q_1$, for three different values of the load $\alpha=0.0, 0.0025, 0.005$ are shown as a function of the global inhibition level $\lambda$, on the $2D$ flat torus. In each plot three curves are shown, for three corresponding values of $\delta=0.3,0.4,0.5$. The magnetization of a coherent state indicates the relative volume of the coherent neural activity: a coherent state with $q_1=0.3$, for example, occupies a volume of $0.3 V$ of the total volume of the manifold it is embedded on (the $2d$ flat torus in this case, with $V=L^2$).}
    \label{fig:2dprofiles}
\end{figure}
The $2D$ flat torus is parametrized as the square $[0,L]\times [0,L]$ with periodic boundary conditions, on which the kernel is computed as the convolution of two independent disks, \ie the receptive fields whose centers are separated by the geodesic distance $r$ on $\mathbb T_2$, with intersection area $S(r)$. The kernel appearing in eq. \eqref{eq:hebbiankernel} takes the explicit form:
\begin{subequations}\label{eq:2dtoro}
\begin{align}\label{eq:2dkernel}
	&K(r)=g_\delta^2\slr{\frac{S(r)}{\sigma_\delta^2 L^2 }-1},\\
	&S(r)=\slr{\frac{\delta^2}{2}\arctan\lr{\frac{\sqrt{\delta^2 - r^2}}{r}}-\frac{r}{2} \sqrt{\delta^2-r^2}}\Theta\lr{\delta-r},\\
	&g_\delta^2=\frac{\sigma_\delta}{1-\sigma_\delta}, \quad \sigma_\delta=\pi \lr{\frac{\delta}{2L}}^2
\end{align}
\end{subequations}
The eigenvalues of the kernel \eqref{eq:2dkernel} read
\begin{align}\label{eq:lambda2d}
\kappa_{\mathbf n} = 
\begin{cases}
	0,& \lvert \mathbf  n\rvert = 0,\\
	2 g_\delta^2 \Jinc^2\lr{\frac{\delta \lvert k_{\mathbf n}\rvert}{2}}, & \lvert \mathbf  n\rvert \geq 1,
	\end{cases}
\end{align}
where $\lvert k_{\mathbf n}\rvert=\frac{2\pi }{L} \lvert \mathbf  n\rvert$ is the magnitude of the wavenumber entering the Fourier transform, \eqref{eq:eigenvals}. Notice that the eigenvalues of the kernels in one and two dimensions, \eqref{eq:lambda1d},\eqref{eq:lambda2d} are analytically similar, with the jinc function, defined as $\Jinc(x)=\frac{J_1(x)}{x}$, where $J_1$ is the Bessel function of the first kind of order one, replacing the $\sinc(x)$ function appearing in eq. \eqref{eq:lambda1d}.\\
The phenomenology of the model on the two-dimensional torus $\mathbb T_2$ is similar to the previous, $1D$ case: the phase diagram, shown in Fig. \ref{fig:PD} (\emph{bottom} plots), is qualitatively similar and shows the presence of the Retrieval and Spin Glass phases (with the Paramagnetic phase, still present, but not displayed for clarity). However, one key difference is that in the two-dimensional model the critical load $\alpha_c$ is smaller than the $1D$ case by, roughly, a factor of three to four.\\
We investigated the retrieval profiles of the model on the two-dimensional torus $\mathbb T_2$, \ie the width of the coherent states appearing in the Retrieval phase, quantified by the global activity $q_1$ level, as a function of $\lambda$ and for various levels of $\alpha$. The results are shown in Fig. \ref{fig:2dprofiles}, which capture a non-linear trend in the curves. In agreement with the global picture provided by the phase diagrams in Fig. \ref{fig:PD} (\emph{bottom} plots), the main effect of increasing $\alpha$ is the destruction of the Retrieval phase, which however survives in narrower ranges of $\lambda$; the size of these regions decreases for larger receptive fields (compare the red lines for $\delta=0.5$ to the blue lines for $\delta=0.3$). It is tempting to speculate that spatial variations of the inhibition $\lambda=\lambda(\mathbf x)$ could produce coherent states of different widths, as observed in biological place fields \cite{mainali2025universal,bats}; we do not pursue this hypothesis here.
Again, the theoretical predictions are validated by MCMC simulations (Fig.~\ref{fig:MC} - \emph{bottom} panel). Specifically, we tested the phase transition at $\delta=0.4$, $\lambda=0.05$, and $T=0$, with a comprehensive finite-size scaling analysis, whose extrapolation is consistent with the predicted value.

\section{Conclusions}
In this paper we have studied continuous attractor neural networks with Hebbian interactions on homogeneous Riemannian manifolds. We have shown that the Battaglia-Treves model (BT), in which couplings are dot products between vector embeddings, admits a second representation in terms of receptive fields in $L^2(\mathcal M)$, and we have named Hebbian Field Networks (HFNs) the class of models built by choosing such fields directly. Couplings are Gram matrices, hence positive semi-definite by construction, and BT is recovered as the finite-rank case whose spectrum is concentrated on the first Fourier mode. For Boolean neurons, the RS free energy of an HFN storing an extensive number of charts depends on the kernel only through its spectrum. As a new example we have solved the model with indicator-function receptive fields, which give a compactly supported triangular kernel, on the one- and two-dimensional flat torus, obtaining the phase diagrams and the dependence of the critical load and of the bump size on the receptive-field width and on the global inhibition. Our paper fits in a stream of existing literature on the statistical mechanical properties of equilibrium and non-equilibrium of the BT model and other CANN models of biological neural networks.\\
A distinctive feature of the HFN is that the population vector order parameter --the continuous analog of the Mattis magnetization-- is now a scalar field over the tuning manifold. This justifies our description of it as a Hebbian field: it represents the collective behavior of neurons that interact via Hebbian receptive fields, a concept that is closely related to that of place field of place cells.\\
Monasson and Rosay have proposed a model that produces bumps of variable width \cite{MonassonRosay}, and have derived its equilibrium properties, as well as its dynamical ones \cite{monasson2015transitions}, showing in particular how it replicates neural oscillations and spontaneous transitions between maps, a property that has also been observed in the BT model. The HFN with indicator fields is related to the MR model, which uses a step-wise kernel, but differs in two respects: the MR kernel is not a Gram matrix of receptive fields, so it does not fall within the class considered here, and the MR model imposes a fixed level of neuronal activity, whereas in the HFN the activity level is controlled softly by the global inhibition $\lambda$ and also depends on $\beta$ and $\alpha$.\\
The phase diagram of the HFN has been derived, in this paper, on the flat torus in one and two dimensions; crucially, the final expression of the quenched free energy is valid on any homogeneous Riemannian manifold, once the Fourier spectrum is replaced by the appropriate Laplacian spectrum. The resulting phenomenology of HFNs  changes drastically depending on the geometric topology of the underlying space. In particular, the ability of HFN of producing coherent states that can move freely on the manifold without any energy cost (which is what ultimately characterizes CANNs) depends on the existence of an isometry symmetry group, such as translations on flat manifolds, or rotations on the sphere, inherited by the tuning manifold. It is an interesting question to analyze what happens when this symmetry is broken. First of all, we notice that such symmetry can be broken by a non-flat prior over neurons' coordinates, even though the manifold itself is homogeneous. In a finite realistic network, inhomogeneities always arise by virtue of statistical fluctuations, and the symmetry group is therefore explicitly broken. The dynamical effect associated with this is the presence of the so-called pinning forces, that can be viewed as the result of a rugged energy landscape across close attractors. Such forces cause the bump state to get stuck in regions where the relative density of neurons is higher; however, in the thermodynamic limit these forces disappear, because the statistical fluctuations that originate them vanish. The situation changes when the prior over neurons' coordinates is intrinsically non-flat. The pinning forces do not disappear in the thermodynamic limit and they become a fundamental property of the model. Coherent states are now localized, because the isometry symmetry on the manifold is explicitly broken.\\
The problem of deriving the neuronal density prior from data defines the learning problem. Analyses can be done to learn manifold's representations of biological data, together with the disposition of neurons on the manifold itself. The main goal of this analysis would be to show how the neural manifold (typically observed in recorded neuronal activity) would be used to infer the underlying tuning manifold (that describes the locus of local interactions among neurons). We remark that this is not the subject of this work, and we leave it as an open question that will be addressed in the future.\\
The second open question is to extend this analysis to account for Replica Symmetry Breaking (RSB) effects on HFNs, and in general, the study of the stability of the solution of the self-consistency equations in the Retrieval phase: as every attractor model, such as the Hopfield network, we heuristically expect the Retrieval phase to become unstable above a critical load, say $\alpha_{AT}(T)$ that defines the AT line, indicating where the RS solution becomes unstable and RSB has to be accounted for an accurate description of the physics of the model.
The destabilization of the attractors leads to the appearance of metastable states, which in the context of continuous attractors show up in the form of transitions and oscillations between maps: a state that looks coherent in one map spontaneously morphs into a coherent state in another map in a cyclic way, as observed in the MR and the BT model.
Another interesting application is the extension of the HFN to asymmetric couplings,
leading to the emergence of a chaotic phase. Asymmetric interactions, in fact, have been shown to play an important role in biological neural networks, and in place and grid cells in particular, where they are believed to provide a source of neural noise that drives the dynamics out of its equilibrium states. Several models of spatial navigation have shown that this driving force can be modulated according to kinematic quantities (such as the velocity of the animal in its environment, as reconstructed by its sensory inputs), effectively making the model able to track the animal's motion in space, in a similar way to how biological place and grid cells seem to operate.

\paragraph{Acknowledgements}
We acknowledge support from the U.S. Department of Energy/Office of Science Advanced Scientific Computing Research Program.

\begin{appendices}

\section{Derivation of the Free Energy with the Replica Trick}
\label{app:RT}

The replica trick \eqref{eq:RT} allows us to compute the free energy by evaluating the replicated partition function $\expect Z_N^n$. As standard in the AGS theory, we isolate the signal contribution, given by the chart $\mu=1$, from the noise given by the condensation of the remaining $\mu>1$ charts. This allows us to factorize two contributions in the replicated partition function, given that the quenched expectation over the chart factorizes as well as $\expect = \mathbb E_{\bb \eta^1}\mathbb E_{\bb \eta^{\mu>1}}$; the replicated partition function then reads
\begin{align}\nonumber
    &\expect Z_N^n=\expect\lr{\prod_{a=1}^n\sum_{\{ s^a \}}} \exp\slr{\frac{\beta}{2NV}\sum_{\mu,a}\sum_{i,j} \bb \eta^\mu_i \cdot \bb \eta^\mu_j \: s_i^a s_j^a - \frac{\beta \lambda}{2N}\sum_a\lr{\sum_i s_i^a}^2}=\expect\lr{\prod_{a=1}^n\sum_{\{ s^a \}}} \times\\ \label{eq:repZ}
    &\times\exp\slr{\frac{\beta}{2NV}\sum_{a} \int_{\mathcal{M}}d\mu(\mathbf{x}) \lr{\sum_{i}\eta^1_i(\mathbf{x}) s_i^a}^2 +
    \frac{\beta}{2NV}\sum_{a,\mu>1} \int_{\mathcal{M}}d\mu(\mathbf{x}) \lr{\sum_{i}\eta^\mu_i(\mathbf{x}) s_i^a}^2    
    - \frac{\beta \lambda}{N}\sum_a\lr{\sum_i s_i^a}^2}.
\end{align}
In the last line we recognize three independent order parameters, \ie $\frac{1}{N}\sum_{i}\eta^1_i(\mathbf{x}) s_i^a$, $\frac{1}{\sqrt N}\sum_{i}\eta^\mu_i(\mathbf{x}) s_i^a$, and $\frac{1}{N}\sum_i s_i^a$. The first order parameter, which we indicate as $\mathbf y^1_a$, is the overlap between the signal and the relative retrieved chart $\mu=1$ 
(the signal is characterized by the fact that we assume that the neuronal state $s_i$ is a coherent state in the $\mu=1$ chart, and that, as a consequence, it looks disordered in the other charts $\mu>1$ since each chart is \emph{i.i.d.}); the second order parameter $\mathbf y^\mu_a$ is the overlap of the signal with the remaining charts for $\mu>1$;
the third, $m_a$, is the measure of the global activity of the model.
Hence, we introduce the order parameters $\mathbf y^1_a,\mathbf y^\mu_a, m_a$ by using the delta functions identities
\begin{subequations}
\begin{align}
    &\prod_{a}\glr{\int dm_a \ \delta\lr{N m_a-\sum_{i=1}^N s_i^a}}=1,\\
    &\prod_{a}\glr{\int \mathcal D\mathbf y^1_a \ \delta\lr{N\mathbf y^1_a-\sum_{i=1}^N \bb \eta_i^1 s_i^a}}=1,\\
    &\prod_{a,\mu>1}\glr{\int \mathcal D\mathbf y^\mu_a \ \delta\lr{\mathbf y^\mu_a-\frac{1}{\sqrt N}\sum_{i=1}^N \bb \eta_i^\mu s_i^a}}=1,
\end{align}
\end{subequations}
and their conjugate moments $\hat{\mathbf{y}}^1_a,\hat{\mathbf{y}}^\mu_a, \hat{m}_a$:
\begin{subequations}
\begin{align}
    &\int \{dm_a d\hat m_a\} \ \exp\slr{i\sum_a \hat{m}_a \lr{Nm_a-\sum_{i=1}^N s_i^a}}=1,\\
    &\int \{\mathcal D \mathbf y_a^1 \mathcal D\hat{\mathbf y}_a^1\} \ \exp\slr{i\sum_a\hat{\mathbf{y}}^1_a \cdot\lr{N\mathbf y^1_a- \sum_{i=1}^N \bb \eta_i^1 s_i^a}}=1,\\
    &\int \{\mathcal D \mathbf y_a^\mu \mathcal D\hat{\mathbf y}_a^\mu\} \ \exp\slr{i\sum_{a,\mu>1}\hat{\mathbf{y}}^\mu_a \cdot\lr{\mathbf y^\mu_a- \frac{1}{\sqrt N} \sum_{i=1}^N \bb \eta_i^\mu s_i^a}}=1.
\end{align}
\end{subequations}
The replicated partition function \eqref{eq:repZ} reads
\begin{align}\label{eq:Zn}\nonumber
    \expect Z_N^n&=\expect\int \{\mathcal D\mathbf y_a^1 \mathcal D\hat{\mathbf y}_a^1\} \{\mathcal D \mathbf y_a^\mu \mathcal D\hat{\mathbf y}_a^\mu\}\{dm_a d\hat m_a\}\sum_{\{s^a\}}\exp\Bigg[ iN\sum_a m_a\hat m_a - i\sum_{a,i}\hat m_a s_i^a +\\\nonumber
    &+iN\sum_a \mathbf y^1_a\cdot \hat{ \mathbf y}^1_a - i\sum_{a,i} \hat{\mathbf y}^1_a \cdot \bb \eta_i^1 \ s_i^a+ i\sum_{a,\mu>1} \mathbf y^\mu_a \cdot  \hat{\mathbf y}^\mu_a-\frac{i}{\sqrt {N}}\sum_{a,i,\mu>1} \hat {\mathbf y}^\mu_a \cdot \bb\eta^\mu_i \ s_i^a +\\
    &+\frac{\beta N}{2V}\sum_a \norm{\mathbf y^1_a}^2+ \frac{\beta}{2V}\sum_{a,\mu>1}\norm{\mathbf y^\mu_a}^2-\beta N\lambda \sum_a m_a^2\Bigg],
\end{align}
where the scalar products are intended as integrals over the manifold $\mathcal M$, namely: $\mathbf y^1_a\cdot \hat{ \mathbf y}^1_a =\int_{\mathcal{M}}d\mu(\mathbf{x}) \:y^1_a(\mathbf{x})\hat y^1_a(\mathbf{x})$, 
$\hat{\mathbf y}^\mu_a \cdot \bb \eta_i^\mu=\int_{\mathcal{M}}d\mu(\mathbf{x})\ \hat{y}^\mu_a(\mathbf{x}) \eta^\mu_i(\mathbf{x})$, 
$\mathbf y^\mu_a \cdot \hat{\mathbf y}^\mu_a=\int_{\mathcal{M}}d\mu(\mathbf{x})\ y^\mu_a(\mathbf{x}) \hat{y}^\mu_a(\mathbf{x})$, 
$\hat {\mathbf y}^\mu_a \cdot \bb\eta^\mu_i=\int_{\mathcal{M}}d\mu(\mathbf{x})\ \hat{y}^\mu_a(\mathbf{x})\eta^\mu_i(\mathbf{x})$,
$\norm{\mathbf y^1_a}^2=\int_{\mathcal{M}}d\mu(\mathbf{x}) \lr{y^1_a(\mathbf{x})}^2$ and
$\norm{\mathbf y^\mu_a}^2=\int_{\mathcal{M}}d\mu(\mathbf{x}) \lr{y^\mu_a(\mathbf{x})}^2$.\\
The expectation over the $\mu>1$ maps can be now performed and gives
\begin{align}\label{eq:noise}\nonumber
    \mathbb E_{\bb \eta^{\mu>1}} &\exp\slr{\frac{i}{\sqrt {N}}\sum_{a,i,\mu>1} s_i^a\int_{\mathcal{M}}d\mu(\mathbf{x})\ \hat y^\mu_a(\mathbf{x})\eta^\mu_i(\mathbf{x})}\sim\prod_{\mu>1,i}\mathbb E_{\bb \eta^{\mu>1}_i} \Bigg[ 1-\frac{i}{\sqrt {N}}\sum_{a} s_i^a\int_{\mathcal{M}}d\mu(\mathbf{x})\ \hat y^\mu_a(\mathbf{x})\eta^\mu_i(\mathbf{x})+\\
    &-\frac{1}{2N}\sum_{a,b} s_i^a s_i^b\int_{\mathcal{M} \times \mathcal{M}}d\mu(\mathbf{x})_1 d\mu(\mathbf{x})_2\ \hat y^\mu_a(\mathbf{x}_1) \hat y^\mu_b(\mathbf{x}_2)\ \eta^\mu_i(\mathbf{x}_1) \eta^\mu_i(\mathbf{x}_2) + \mathcal{O}(N^{-3/2})\Bigg].
\end{align}
The linear term is zero because it involves the first moment of the $\bb \eta$ field, see eq. \eqref{eq:unitarymaps1}.
The quadratic terms contain the factor
\begin{align}
    \mathbb E_{\bb \eta^{\mu>1}_i} \glr{ \eta^\mu(\mathbf x_1,\mathbf x_i)\ \eta^\mu(\mathbf x_2,\mathbf x_i)}=\frac{1}{V}\int_{\mathcal{M}}d\mu(\mathbf{x}_i)\ \eta^\mu(\mathbf x_1,\mathbf x_i)\ \eta^\mu(\mathbf x_2,\mathbf x_i)= K(\mathbf x_1,\mathbf x_2),
\end{align}
which gives the kernel according to definition \eqref{eq:HK}.
Hence we can write eq.\eqref{eq:noise} as
\begin{align}\nonumber
    &\prod_{\mu>1,i}\lr{1-\frac{1}{2N}\sum_{a,b} s_i^a s_i^b\int_{\mathcal{M} \times\mathcal{M}}d\mu(\mathbf{x})_1 d\mathbf x_2\ K(\mathbf x_1,\mathbf x_2)\ \hat y^\mu_a(\mathbf x_1) \hat y^\mu_b(\mathbf x_2) + \mathcal{O}(N^{-3/2})}\sim\\
    &\sim\exp\lr{-\frac{1}{2N}\sum_{a,b}\sum_{\mu>1}\sum_i s_i^a s_i^b\ \hat{\mathbf y}^\mu_a \mathbf K \hat{\mathbf y}^\mu_b},
\end{align}
where we have implicitly defined the quadratic form
\begin{align}
    \hat{\mathbf y}^\mu_a \mathbf K \hat{\mathbf y}^\mu_b \equiv\int_{\mathcal{M} \times\mathcal{M}}d\mu(\mathbf{x}_1) d\mu(\mathbf x_2)\ K(\mathbf x_1,\mathbf x_2)\ \hat y^\mu_a(\mathbf x_1) \hat y^\mu_b(\mathbf x_2) .
\end{align}
After introducing the overlap $q_{ab}$ and its conjugate $\hat q_{ab}$, eq.\eqref{eq:Zn} reads
\begin{align}\label{eq:Zn2}
    \nonumber
    &\expect Z_N^n=\int \{\mathcal Dy_a^1 \mathcal D\hat y_a^1\} \{dm_a d\hat m_a\}\{dq_{ab}d\hat q_{ab}\}\times\\\nonumber
    &\times\exp\Bigg\{ iN\sum_a m_a\hat m_a +iN\sum_a \mathbf y^1_a\cdot \hat{\mathbf y}^1_a+iN\sum_{ab}q_{ab}\hat q_{ab}+\frac{\beta N}{2V}\sum_a \norm{\mathbf y^1_a}^2
    -\beta N\lambda \sum_a m_a^2+\\\nonumber
    &+P\ln\int\{\mathcal D\mathbf y_a \mathcal D\hat{\mathbf y}_a\}\exp\lr{i\sum_{a} \mathbf y_a \cdot \hat{\mathbf y}_a - \frac{1}{2}\sum_{a,b}q_{ab} \ \hat{\mathbf y}_a \mathbf K \hat{\mathbf y}_b + \frac{\beta}{2V}\sum_{a}\norm{\mathbf y_a}^2}+\\
    &+N\expect \ln\sum_{s^a}\exp\lr{-i\sum_{a}\hat m_a s^a -i\sum_{a}s^a\  \hat{\mathbf y}^1_a \cdot \bb \eta^1 - i\sum_{a,b}\hat q_{ab}\sum_i s^a s^b}\Bigg\}.
\end{align}
The Gaussian integral in $\mathcal D\hat{\mathbf y}$ appearing in the third line of the latter equation can be computed and reads (apart from global constants that vanish in the thermodynamic limit):
\begin{align}\nonumber
    &\int \lr{\prod_a \mathcal D\hat{\mathbf y}_a}\exp\lr{-\frac{1}{2}\sum_{a,b}q_{ab} \ \hat{\mathbf y}_a \mathbf K \hat{\mathbf y}_b + i\sum_{a} \mathbf y_a \cdot \hat{\mathbf y}_a}\sim\\
    &\sim\frac{1}{\sqrt{\det \bb Q}}\frac{1}{\sqrt{\det \bb K}}\exp\lr{-\frac{1}{2} \sum_{a,b}\int_{\mathcal{M} \times \mathcal{M}}d\mu(\mathbf{x}_1) d\mu(\mathbf x_2)\ y_a(\mathbf x_1)\lr{\bb Q^{-1}}_{ab}K^{-1}(\mathbf x_1,\mathbf x_2)y_b(\mathbf x_2)},
\end{align}
where $\{\bb Q\}_{ab}=q_{ab}$. Integrating the latter quantity over $\mathbf y_a$ (and including in the following equation the term $\frac{\beta}{2V}\sum_{a}\norm{\mathbf y_a}^2$ from eq. \eqref{eq:Zn2} in the exponential) we get
\begin{align}\nonumber
    \int \lr{\prod_a \mathcal D\mathbf y_a} \exp&\lr{\frac{\beta}{2V}\sum_{a} \norm{\mathbf y_a}^2-\frac{1}{2} \sum_{a,b}\int_{\mathcal{M} \times \mathcal{M}}d\mu(\mathbf{x}_1) d\mu(\mathbf x_2)\ y_a(\mathbf x_1)\lr{\bb Q^{-1}}_{ab}K^{-1}(\mathbf x_1,\mathbf x_2)y_b(\mathbf x_2)}\sim\\
    &\sim\frac{1}{\sqrt{\det \bb \psi^{-1}}},
\end{align}
where
\begin{align}
    \psi_{ab}^{-1}(\mathbf x_1,\mathbf x_2)\equiv \bb Q^{-1}_{ab}K^{-1}(\mathbf x_1,\mathbf x_2)-\frac{\beta}{V}\ \delta_{ab}\ \delta(\mathbf x_1-\mathbf x_2).
\end{align}
The product of the determinants can be written as
\begin{align}
    \frac{1}{\sqrt{\det \bb Q}}\frac{1}{\sqrt{\det \bb K}}\frac{1}{\sqrt{\det \bb \psi^{-1}}}=\frac{1}{\sqrt{\det \lr{\bb 1 \bb \delta-\frac{\beta}{V} \bb Q \bb K}}},
\end{align}
where
\begin{align}
    \lr{\bb 1 \bb \delta-\frac{\beta}{V} \bb Q \bb K}_{ab}(\mathbf x_1,\mathbf x_2)\equiv \delta_{ab}\delta(\mathbf x_1-\mathbf x_2)-\frac{\beta}{V} q_{ab}K(\mathbf x_1,\mathbf x_2).
\end{align}
Equation \eqref{eq:Zn2} then reads
\begin{align}\label{eq:Zn3}
    \nonumber
    \expect Z_N^n=&\int \{\mathcal D\mathbf y_a^1 \mathcal D\hat{\mathbf y}_a^1\} \{dm_a d\hat m_a\}\{dq_{ab}d\hat q_{ab}\}\exp\Bigg\{ iN\sum_a m_a\hat m_a +iN\sum_a\mathbf y^1_a \cdot \hat{\mathbf y}^1_a+iN\sum_{ab}q_{ab}\hat q_{ab}\\\nonumber
    &+\frac{\beta N}{2V}\sum_a \norm{\mathbf y^1_a}^2 -\beta N\lambda \sum_a m_a^2-\frac{P}{2}\ln\det\lr{\bb 1 \bb \delta-\frac{\beta}{V} \bb Q \bb K}+\\
    &+N\expect \ln\sum_{s^a}\exp\lr{-i\sum_{a}\hat m_a s^a -i\sum_{a}s^a\ \hat{\mathbf y}^1_a \cdot \bb \eta^1 - i\sum_{ab}\hat q_{ab}\sum_i s^a s^b} \Bigg\}.
\end{align}
As standard in replica computations, we exchange the limits in eq. \eqref{eq:RT}, and perform first the limit $N\to \infty$:
\begin{align}
    \lim_{N\to\infty}\frac{1}{N}\ln\expect Z_N^n=\extr \Phi
\end{align}
where
\begin{align}\nonumber
    &\Phi=i\sum_a m_a\hat m_a +i\sum_a \mathbf y^1_a \cdot \hat{\mathbf y}^1_a+i\sum_{ab}q_{ab}\hat q_{ab}+\frac{\beta}{2V}\sum_a \norm{\mathbf y^1_a }^2-\beta\lambda \sum_a m_a^2+\\
    &-\frac{\alpha}{2}\ln\det\lr{\bb 1 \bb \delta-\frac{\beta}{V} \bb Q \bb K}+\expect \ln\sum_{s^a}\exp\lr{-i\sum_{a}\hat m_a s^a -i\sum_{a}s^a \hat{\mathbf y}^1_a \cdot \bb \eta - i\sum_{ab}\hat q_{ab}\sum_i s^a s^b}.
\end{align}
Under the RS assumption:
\begin{align}
    &y^1_a(\mathbf{x})=y(\mathbf{x})\\
    &\hat y^1_a(\mathbf{x})=i\hat y(\mathbf{x})\\
    &m_a=m\\
    &\hat m_a= i\hat m\\
    &q_{ab}=q_1\delta_{ab}+q_2(1-\delta_{ab})\\
    &\hat q_{ab}=i \hat q_1\delta_{ab}+i \hat q_2(1-\delta_{ab})
\end{align}
The RS free energy then reads
\begin{align}\label{eq:free}
    \beta f_{RS}=-&\lim_{n\to0}\frac{1}{n}\extr\Phi_{RS}=m\hat m + \mathbf y \cdot \hat{\mathbf y} + q_1 \hat q_1 - q_2 \hat q_2 - \frac{\beta}{2V}\norm{\mathbf y}^2+\beta\lambda m^2+\nonumber\\
    &+\frac{\alpha}{2}\sum_{\mathbf n \in \mathbb Z^D} \ln \lr{1-\beta \kappa_{\mathbf n} (q_1-q_2)}-\frac{\alpha\beta q_2}{2}\sum_{\mathbf n \in \mathbb Z^D}\frac{\kappa_{\mathbf n}}{1-\kappa_{\mathbf n}\beta(q_1-q_2)}+\nonumber\\
    &-\expect \int Du\ \ln \slr{1+\exp\lr{\hat m+\hat q_1-\hat q_2+\sqrt{2\hat q_2}\ u+ \hat{\mathbf y}\cdot \bb \eta}}  .
\end{align}
In the latter equation for the $RS$ free energy, we used the decomposition of the kernel in its volume-intensive eigenvalues $\kappa_{\mathbf n}=\lambda_{\mathbf n}/V$, where
\begin{align}
    &\det K(\mathbf x,\mathbf x')=\prod_{\mathbf n} \lambda_{\mathbf n}\\
    &\int_{\mathcal M} d\mu(\mathbf z) K(\mathbf x, \mathbf z)\phi_{\mathbf n}(\mathbf z)=\lambda_{\mathbf n}\phi_{\mathbf n}(\mathbf x)
\end{align}
where $\mathbf n=(n_1,n_2,\dots,n_D) \in \mathbb Z^D$ is the multidimensional index.\\
Let us stress that the computations made so far hold for any translation-invariant, symmetric definition of the maps $\bb \eta_i$ that respects two conditions \eqref{eq:unitarymaps1},\eqref{eq:unitarymaps2}.

\section{Saddle point equations}
Now we are able to give an explicit expression for the free energy, which reads
\begin{align}\nonumber
    \beta f_{RS}=-\beta \lambda m^2 + &\frac{\beta}{2V}\int_{\mathcal{M}}d\mu(\mathbf{x}) \lr{y(\mathbf x)}^2 + q_1 \hat q_1 - q_2 \hat q_2 +\\\nonumber
    &-\int_{\mathcal{M}}d\rho(\mathbf{x})\int Du\ \ln \slr{1+\exp\lr{-2\beta\lambda m+\hat q_1-\hat q_2+\sqrt{2\hat q_2}\ u+\frac{\beta}{V}\int_{\mathcal{M}}d\mu(\mathbf{x})\ y(\mathbf x) \eta(\mathbf x,\mathbf z)}}  +\\
    &+\frac{\alpha}{2}\sum_{\mathbf n \in \mathbb Z^D} \ln \lr{1-\beta \kappa_{\mathbf n} (q_1-q_2)}-\frac{\alpha\beta q_2}{2}\sum_{\mathbf n \in \mathbb Z^D}\frac{\kappa_{\mathbf n}}{1-\kappa_{\mathbf n}\beta(q_1-q_2)},
\end{align}
where we removed $\hat m=-2\beta \lambda m$ and $\hat y(x)=\frac{\beta}{V}y(x)$ by using the saddle points $\pder[f_{RS}]{m}=0$ and $\pder[f_{RS}]{y(\mathbf x)}=0$ respectively.\\
Now we can impose the saddle-point conditions $\pder[f_{RS}]{q_1}=0, \pder[f_{RS}]{q_2}=0$, from which we get
\begin{align}
    &\hat q_1=\frac{\alpha \beta}{2}\sum_{\mathbf n \in \mathbb Z^D}\kappa_{\mathbf n} \frac{1-\kappa_{\mathbf n} \beta q_1+2 \kappa_{\mathbf n} \beta q_2}{\lr{1-\kappa_{\mathbf n} \beta(q_1-q_2)}^2},\\
    &\hat q_2=\frac{\alpha\beta^2 q_2}{2}\sum_{\mathbf n \in \mathbb Z^D}\slr{\frac{\kappa_{\mathbf n}}{1-\kappa_{\mathbf n} \beta(q_1-q_2)}}^2.
\end{align}
Finally, the free energy reads
\begin{align}
    \nonumber
    &&\beta f_{RS}=-\beta \lambda m^2 + \frac{\beta}{2}\int_{\mathcal{M}}d\rho(\mathbf{x})\ y(\mathbf x)^2 
    +\frac{\alpha\beta}{2}\sum_{\mathbf n \in \mathbb Z^D}\kappa_n\frac{q_1 -\beta\kappa_{\mathbf n}(q_1-q_2)^2}{\lr{1-\kappa_{\mathbf n} \beta(q_1-q_2)}^2}+\frac{\alpha}{2}\sum_{\mathbf n \in \mathbb Z^D} \ln \lr{1-\beta \kappa_{\mathbf n} (q_1-q_2)}+\\
    &&-\frac{\alpha\beta q_2}{2}\sum_{\mathbf n \in \mathbb Z^D}\frac{\kappa_{\mathbf n}}{1-\kappa_{\mathbf n}\beta(q_1-q_2)}-\int_{\mathcal M} d\rho(\mathbf z) \int Du\ \ln \lr{1+\exp\lr{\beta h(\mathbf z, u)}},
\end{align}
with
\begin{equation}
    h(\mathbf z, u)=-2\lambda m
    +\frac{\alpha}{2}\sum_{\mathbf n \in \mathbb Z^D}\frac{\kappa_{\mathbf n}}{1-\kappa_{\mathbf n}\beta(q_1-q_2)}
    +\int_{\mathcal{M}}d\rho(\mathbf{x})\ y(\mathbf x) \eta(\mathbf x,\mathbf z)+u\ \sqrt{\alpha q_2\sum_{\mathbf n \in \mathbb Z^D}\slr{\frac{\kappa_{\mathbf n}}{1-\kappa_{\mathbf n}\beta(q_1-q_2)}}^2}.
\end{equation}

\end{appendices}

\newpage
\printbibliography

@article{zhang1996representation,
  title={Representation of spatial orientation by the intrinsic dynamics of the head-direction cell ensemble: a hierarchical network model},
  author={Zhang, Kan},
  journal={Journal of Neuroscience},
  volume={16},
  number={6},
  pages={2112--2126},
  year={1996}
}

@article{gardner2022toroidal,
  title   = {Toroidal topology of population activity in grid cells},
  author  = {Gardner, Richard J. and Hermansen, Erik and Pachitariu, Marius and Burak, Yoram and Baas, Nils A. and Dunn, Benjamin A. and Moser, May-Britt and Moser, Edvard I.},
  journal = {Nature},
  volume  = {602},
  number  = {7895},
  pages   = {123--128},
  year    = {2022},
  doi     = {10.1038/s41586-021-04268-7}
}

@article{samsonovich1997path,
  title={Path integration and cognitive mapping in a continuous attractor neural network model},
  author={Samsonovich, Alexei and McNaughton, Bruce L},
  journal={Journal of Neuroscience},
  volume={17},
  number={15},
  pages={5900--5920},
  year={1997}
}

@article{compte2000synaptic,
  title={Synaptic mechanisms and network dynamics underlying spatial working memory in a cortical network model},
  author={Compte, Albert and Brunel, Nicolas and Rakic, Pasko and Wang, Xiao-Jing},
  journal={Cerebral cortex},
  volume={10},
  number={10},
  pages={910--923},
  year={2000}
}

@article{monasson2015transitions,
  title={Transitions between spatial attractors in place-cell models},
  author={Monasson, R{\'e}mi and Rosay, Sophie},
  journal={Physical review letters},
  volume={115},
  number={9},
  pages={098101},
  year={2015},
  publisher={APS}
}

@article{bats,
  title={Multiscale representation of very large environments in the hippocampus of flying bats},
  author={Eliav, Tamir and Maimon, Shir R and Aljadeff, Johnatan and Tsodyks, Misha and Ginosar, Gily and Las, Liora and Ulanovsky, Nachum},
  journal={Science},
  volume={372},
  number={6545},
  pages={eabg4020},
  year={2021},
  publisher={American Association for the Advancement of Science}
}

@article{AGS,
  title = {Storing Infinite Numbers of Patterns in a Spin-Glass Model of Neural Networks},
  author = {Amit, Daniel J. and Gutfreund, Hanoch and Sompolinsky, H.},
  journal = {Phys. Rev. Lett.},
  volume = {55},
  issue = {14},
  pages = {1530--1533},
  numpages = {0},
  year = {1985},
  month = {Sep},
  publisher = {American Physical Society},
  doi = {10.1103/PhysRevLett.55.1530},
  url = {https://link.aps.org/doi/10.1103/PhysRevLett.55.1530}
}

@article{di2025role,
  title={The role of oscillations in grid cells’ toroidal topology},
  author={Di Sarra, Giovanni and Jha, Siddharth and Roudi, Yasser},
  journal={PLOS Computational Biology},
  volume={21},
  number={1},
  pages={e1012776},
  year={2025},
  publisher={Public Library of Science San Francisco, CA USA}
}

@article{seelig2015neural,
  title={Neural dynamics for landmark orientation and angular path integration},
  author={Seelig, Johannes D and Jayaraman, Vivek},
  journal={Nature},
  volume={521},
  number={7551},
  pages={186--191},
  year={2015},
  publisher={Nature Publishing Group UK London}
}

@article{kim2017ring,
  title={Ring attractor dynamics in the Drosophila central brain},
  author={Kim, Sung Soo and Rouault, Herv{\'e} and Druckmann, Shaul and Jayaraman, Vivek},
  journal={Science},
  volume={356},
  number={6340},
  pages={849--853},
  year={2017},
  publisher={American Association for the Advancement of Science}
}

@article{mainali2025universal,
  title={Universal statistics of hippocampal place fields across species and dimensionalities},
  author={Mainali, Nischal and da Silveira, Rava Azeredo and Burak, Yoram},
  journal={Neuron},
  volume={113},
  number={7},
  pages={1110--1120},
  year={2025},
  publisher={Elsevier}
}

@article{chung2021neural,
  title={Neural population geometry: An approach for understanding biological and artificial neural networks},
  author={Chung, SueYeon and Abbott, Larry F},
  journal={Current opinion in neurobiology},
  volume={70},
  pages={137--144},
  year={2021},
  publisher={Elsevier}
}

@article{amari1977dynamics,
  title={Dynamics of pattern formation in lateral-inhibition type neural fields},
  author={Amari, Shun-ichi},
  journal={Biological cybernetics},
  volume={27},
  number={2},
  pages={77--87},
  year={1977},
  publisher={Springer}
}

@article{wu2016continuous,
  title={Continuous attractor neural networks: candidate of a canonical model for neural information representation},
  author={Wu, Si and Wong, KY Michael and Fung, Chi Chiu Alan and Mi, Yuanyuan and Zhang, Wenhao},
  journal={F1000Research},
  volume={5},
  year={2016}
}

@book{hebb1949organization,
  title={The organization of behavior: A neuropsychological theory},
  author={Hebb, Donald Olding},
  year={1949},
  publisher={Wiley},
  address={New York}
}

@article{couey2013recurrent,
  title={Recurrent inhibitory circuitry as a mechanism for grid formation},
  author={Couey, Jonathan J and Witoelar, Aree and Zhang, Sheng-Jia and Zheng, Kang and Ye, Jing and Dunn, Benjamin and Czajkowski, Rafal and Moser, May-Britt and Moser, Edvard I and Roudi, Yasser and others},
  journal={Nature neuroscience},
  volume={16},
  number={3},
  pages={318--324},
  year={2013},
  publisher={Nature Publishing Group US New York}
}

@article{hopfield1982neural,
  title={Neural networks and physical systems with emergent collective computational abilities},
  author={Hopfield, John J},
  journal={Proceedings of the National Academy of Sciences},
  volume={79},
  number={8},
  pages={2554--2558},
  year={1982},
  publisher={National Academies}
}

@article{o1971hippocampus,
  title={The hippocampus as a spatial map: Preliminary evidence from unit activity in the freely-moving rat},
  author={O'Keefe, John and Dostrovsky, Jonathan},
  journal={Brain Research},
  volume={34},
  number={1},
  pages={171--175},
  year={1971}
}

@article{moser2008place,
  title={Place cells, grid cells, and the memory of space},
  author={Moser, Edvard I and Kropff, Emilio and Moser, May-Britt},
  journal={Annual Review of Neuroscience},
  volume={31},
  pages={69--89},
  year={2008}
}

@article{battaglia1998attractor,
  title={Attractor networks with local inhibition: can they be used to study the hippocampal place cell system?},
  author={Battaglia, Francesco P and Treves, Alessandro},
  journal={Physical Review E},
  volume={58},
  number={6},
  pages={7738},
  year={1998},
  publisher={APS}
}

@article{Centonze2025Analytical,
  author  = {Centonze, Martino S. and Treves, Alessandro and Agliari, Elena and Barra, Adriano},
  title   = {Analytical Methods for Continuous Attractor Neural Networks},
  journal = {Journal of Statistical Physics},
  year    = {2025},
  volume  = {192},
  number  = {5},
  pages   = {67},
  doi     = {10.1007/s10955-025-03525-4}
}

@article{MonassonRosay,
  title = {Crosstalk and transitions between multiple spatial maps in an attractor neural network model of the hippocampus: Phase diagram},
  author = {Monasson, R. and Rosay, S.},
  journal = {Phys. Rev. E},
  volume = {87},
  issue = {6},
  pages = {062813},
  numpages = {20},
  year = {2013},
  month = {Jun},
  publisher = {American Physical Society},
  doi = {10.1103/PhysRevE.87.062813},
  url = {https://link.aps.org/doi/10.1103/PhysRevE.87.062813}
}

@article{mcnaughton2006path,
  title={Path integration and the neural basis of the'cognitive map'},
  author={McNaughton, Bruce L and Battaglia, Francesco P and Jensen, Ole and Moser, Edvard I and Moser, May-Britt},
  journal={Nature Reviews Neuroscience},
  volume={7},
  number={8},
  pages={663--678},
  year={2006},
  publisher={Nature Publishing Group}
}

@article{langdon2023unifying,
  title={A unifying perspective on neural manifolds and circuits for cognition},
  author={Langdon, Christopher and Genkin, Mikhail and Tatiana, A Engel},
  journal={Nature Reviews Neuroscience},
  volume={24},
  number={6},
  pages={363--377},
  year={2023},
  publisher={Nature Publishing Group}
}

@article{bernardi2020geometry,
  title={The geometry of abstraction in hippocampus and prefrontal cortex},
  author={Bernardi, Silvia and Benna, Marcus K and Rigotti, Mattia and Munuera, Jorge and Fusi, Stefano and Salzman, C Daniel},
  journal={Cell},
  volume={183},
  number={4},
  pages={954--967},
  year={2020},
  publisher={Elsevier}
}

@article{turner2017angular,
  title={Angular velocity integration in a fly heading circuit},
  author={Turner-Evans, Daniel and Wegener, Sophie and Rouault, Herv{\'e} and Franconville, Romain and Wolff, Tanya and Seelig, Johannes D and Druckmann, Shaul and Jayaraman, Vivek},
  journal={elife},
  volume={6},
  pages={e23496},
  year={2017},
  publisher={eLife Sciences Publications Limited}
}

@article{hafting2005microstructure,
  title={Microstructure of a spatial map in the entorhinal cortex},
  author={Hafting, Torkel and Fyhn, Marianne and Molden, Sturla and Moser, May-Britt and Moser, Edvard I},
  journal={Nature},
  volume={436},
  number={7052},
  pages={801--806},
  year={2005}
}

@article{burak2009accurate,
  title={Accurate path integration in continuous attractor network models of grid cells},
  author={Burak, Yoram and Fiete, Ila R},
  journal={PLoS computational biology},
  volume={5},
  number={2},
  pages={e1000291},
  year={2009},
  publisher={Public Library of Science}
}

@article{hubel1962receptive,
  title={Receptive fields, binocular interaction and functional architecture in the cat's visual cortex},
  author={Hubel, David H and Wiesel, Torsten N},
  journal={The Journal of physiology},
  volume={160},
  number={1},
  pages={106--154},
  year={1962},
  publisher={Wiley Online Library}
}

@article{ben1995theory,
  title={Theory of orientation tuning in visual cortex},
  author={Ben-Yishai, Roni and Bar-Or, Lev S and Sompolinsky, Haim},
  journal={Proceedings of the National Academy of Sciences},
  volume={92},
  number={9},
  pages={3844--3848},
  year={1995},
  publisher={National Acad Sciences}
}

@article{barra2010replica,
  title={The replica symmetric approximation of the analogical neural network},
  author={Barra, Adriano and Genovese, Giuseppe and Guerra, Francesco},
  journal={Journal of Statistical Physics},
  volume={140},
  number={4},
  pages={784--796},
  year={2010},
  publisher={Springer}
}

@article{tsodyks1995associative,
  title={Associative memory and hippocampal place cells},
  author={Tsodyks, Misha and Sejnowski, Terrence},
  journal={International journal of neural systems},
  volume={6},
  pages={81--86},
  year={1995},
  publisher={World Scientific}
}

@article{fuhs2006spin,
  title={A spin glass model of path integration in rat medial entorhinal cortex},
  author={Fuhs, Mark C and Touretzky, David S},
  journal={Journal of Neuroscience},
  volume={26},
  number={16},
  pages={4266--4276},
  year={2006},
  publisher={Society for Neuroscience}
}

@article{rolls2006entorhinal,
  title={Entorhinal cortex grid cells can map to hippocampal place cells by competitive learning},
  author={Rolls, Edmund T and Stringer, Simon M and Elliot, Thomas},
  journal={Network: Computation in Neural Systems},
  volume={17},
  number={4},
  pages={447--465},
  year={2006},
  publisher={Taylor \& Francis}
}

@article{redish2001independence,
  title={Independence of effects of temporal proximity and spatial similarity on hippocampal ensemble codes},
  author={Redish, A David and Rosenzweig, Ephron S and Knierim, James J and McNaughton, Bruce L and Barnes, Carol A},
  journal={Journal of Neuroscience},
  volume={21},
  number={4},
  pages={1341--1352},
  year={2001}
}

@book{coolen2005theory,
  title={Theory of neural information processing systems},
  author={Coolen, Anthony CC and K{\"u}hn, Reimer and Sollich, Peter},
  year={2005},
  publisher={OUP Oxford}
}

@article{gu2018map,
  title={A map-like micro-organization of grid cells in the medial entorhinal cortex},
  author={Gu, Yi and Lewallen, Sam and Kinkhabwala, Amina A and Domnisoru, Cristina and Yoon, Kijung and Gauthier, Jeffrey L and Fiete, Ila R and Tank, David W},
  journal={Cell},
  volume={175},
  number={3},
  pages={736--750},
  year={2018},
  publisher={Elsevier}
}

@article{muller1987spatial,
  title={The spatial firing properties of hippocampal complex-spike cells},
  author={Muller, Robert U and Kubie, James L and Ranck Jr, James B},
  journal={Journal of Neuroscience},
  volume={7},
  number={7},
  pages={1935--1950},
  year={1987}
}

@article{nash1956isometric,
  title={The imbedding theorem for Riemannian manifolds},
  author={Nash, John},
  journal={Annals of Mathematics},
  pages={20--63},
  year={1956},
  publisher={JSTOR}
}

@inproceedings{feragen2015geodesic,
  title={Geodesic exponential kernels: When curvature and linearity conflict},
  author={Feragen, Aasa and Lauze, Francois and Hauberg, Soren},
  booktitle={Proceedings of the IEEE conference on computer vision and pattern recognition},
  pages={3032--3042},
  year={2015}
}

@article{aronszajn1950theory,
  title={Theory of reproducing kernels},
  author={Aronszajn, Nachman},
  journal={Transactions of the American Mathematical Society},
  volume={68},
  number={3},
  pages={337--404},
  year={1950},
  publisher={JSTOR}
}

@article{barra2026supralinear,
  title={On the supra-linear storage in dense networks of grid and place cells},
  author={Barra, Adriano and Centonze, Martino S. and Solazzo, Michela Marra and Tantari, Daniele},
  journal={Physica A: Statistical Mechanics and its Applications},
  volume={693},
  pages={131517},
  year={2026},
  publisher={Elsevier},
  doi={10.1016/j.physa.2026.131517}
}

\end{document}